\documentclass[11pt]{article}
\usepackage[margin=1in]{geometry}
\usepackage[T1]{fontenc}
\usepackage{lmodern}
\usepackage{microtype}
\usepackage{amsmath,amssymb}
\usepackage{algorithm}
\usepackage{algorithmic}
\usepackage{graphicx}
\usepackage{textcomp}
\usepackage{xcolor}
\usepackage{booktabs}
\usepackage{array}
\usepackage{enumitem}
\usepackage{pifont}
\usepackage{tikz}
\usetikzlibrary{plotmarks,patterns,calc}
\usepackage{pgfplots}
\pgfplotsset{compat=1.18}
\usepgfplotslibrary{groupplots}
\definecolor{darkpink}{HTML}{C2185B}
\definecolor{navy}{HTML}{14275E}
\usepackage[numbers,sort&compress]{natbib}
\usepackage[colorlinks=true,allcolors=blue!50!black]{hyperref}

\newlength{\figw}
\newlength{\tabw}
\providecommand{\Description}[1]{}

\newcommand{\E}{\mathbb{E}}

\newcommand{\eps}{\varepsilon}
\newcommand{\lam}{\lambda}
\newcommand{\uf}{u_{\mathrm{f}}}
\newcommand{\omf}{\omega_{\mathrm{f}}}
\newcommand{\Eacc}{E_{\mathrm{acc}}}
\newcommand{\epsacc}{\eps_{\mathrm{acc}}}
\newcommand{\epsacchat}{\hat\eps_{\mathrm{acc}}}

\title{Very Low-Precision Preconditioners for Least Squares on GPUs}
\author{Joseph McLaughlin\\University of Oregon\\\texttt{jmclaug2@uoregon.edu}
\and Willow Holton\\University of Oregon\\\texttt{wch@uoregon.edu}
\and Jee Whan Choi\\University of Oregon\\\texttt{jeec@uoregon.edu}}
\date{December 2026}

\begin{document}
\maketitle

\begin{abstract}
Recent GPUs multiply 4-bit and 8-bit matrices faster than 16-bit matrices.
Solving a tall regularized least-squares problem by the normal equations, as in kernel models of large scientific data sets, spends most of its time forming the Gram matrix.
At 4 or 8 bits that matrix can only precondition an iterative solver on the unrounded data, and existing rounding error theory does not say when it is accurate enough.
We characterize each entry's rounding error by its mean, variance, and bound, which yields one error bound for the regularized Gram matrix across floating-point, block floating-point, and fixed-point formats.
Stochastic rounding adds the squared rounding errors to the diagonal, and the conversion measures and removes them exactly.
For bounded entries and rounding steps at a fixed feature count and fixed positive regularization parameter, the rounding part of the bound then shrinks as $m^{-1/2}$ in the row count $m$.
Additional rows make up for a coarser format, whereas the bias of round to nearest can persist however many rows are added.
The analysis gives a criterion that chooses the format before the solve, and the Cholesky factor of the rounded Gram matrix preconditions LSQR on the original data.
In every tested configuration that this criterion marks eligible on NVIDIA B300 and H200 GPUs, the accuracy target is met within three data passes.
With 8,192 or more stored features, the solver runs up to $2.3\times$ faster than the fastest baseline built on a 16-bit Gram matrix and up to $4.1\times$ faster than TF32.
\end{abstract}

\section{Introduction}
\label{sec:intro}

Recent GPUs multiply 8-bit and 4-bit matrices faster than 16-bit ones.
On an NVIDIA B300, we profile the product that forms a Gram matrix $A^TA$ as up to $4.3\times$ faster at 4 bits than at 16 bits.
In single precision (FP32) the same product is in turn about 20 times slower than at 16 bits.
This product is the bottleneck of tall ridge regression solved through the normal equations, as when kernel models (nonlinear regressions, here approximated by ridge regression on random features) are fitted to large simulation or instrument data sets.
Kernel ridge regression is fitted at scale in genomics and in large-scale learning~\cite{ltaief2024gwas,meanti2020kernel}, and tuning a kernel refits the model for every bandwidth and every draw of the features, each with a new Gram matrix.
For a problem with $m$ rows and $n$ features, the cost of a pass over the data is $O(mn)$, while forming the Gram matrix is $O(mn^2)$.
In our experiments the product takes most of a 16-bit solve.
Typically, 4- and 8-bit formats are too coarse for a direct solve, so the Cholesky factor of the Gram matrix instead preconditions an iterative solver on the original data, since a preconditioner needs only a bounded relative error and not a small error in each entry.

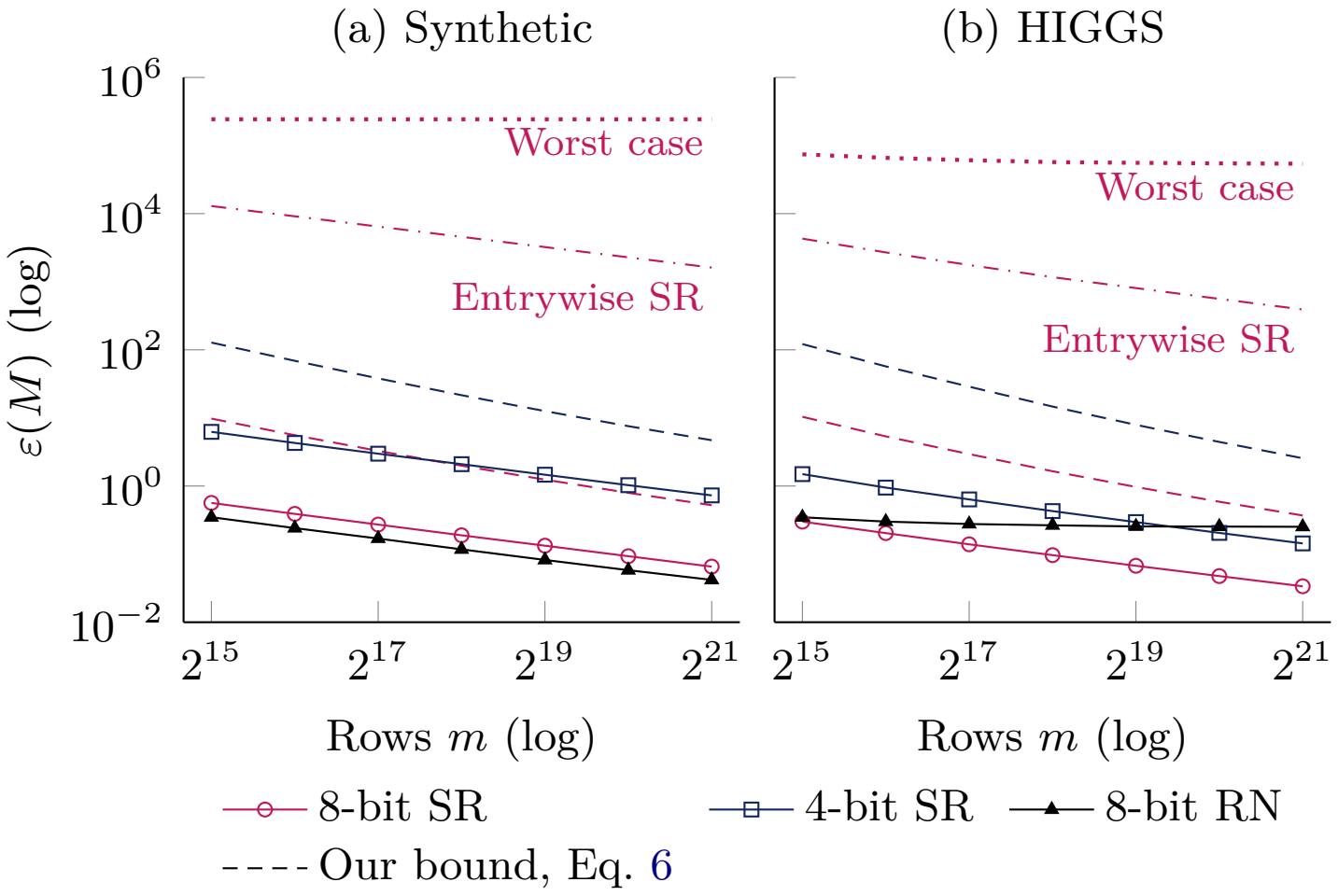
\begin{figure}[tbp]
\centering
\begin{tikzpicture}
\begin{groupplot}[
  group style={group size=2 by 1, horizontal sep=7pt, yticklabels at=edge left, ylabels at=edge left},
  scale only axis, width=0.385\figw, height=1.52in,
  xmode=log, log basis x=2, ymode=log,
  xmin=26000, xmax=2650000, ymin=1e-2, ymax=1e6,
  xtick={32768,131072,524288,2097152},
  xticklabels={$2^{15}$,$2^{17}$,$2^{19}$,$2^{21}$},
  ytick={1e-2,1e0,1e2,1e4,1e6},
  axis x line*=bottom, axis y line*=left,
  xlabel={Rows $m$ (log)},
  tick label style={font=\footnotesize}, label style={font=\footnotesize},
  title style={font=\footnotesize, yshift=-5pt},
  every axis plot/.append style={mark size=1.4pt},
]
\nextgroupplot[title={(a) Synthetic}, ylabel={$\eps(M)$ (log)}, ylabel style={yshift=-4pt},
  legend to name=figrowslegend, legend columns=3,
  legend style={font=\footnotesize, draw=none, /tikz/every even column/.append style={column sep=5pt}}, legend cell align={left}]
\addplot[darkpink, dotted, thick, forget plot] coordinates {(32768,243260) (65536,243114) (131072,242967) (262144,242947) (524288,242887) (1048576,242911) (2097152,242878)};
\addplot[darkpink, dash dot, forget plot] coordinates {(32768,12929.6) (65536,9136.81) (131072,6457.13) (262144,4565.43) (524288,3227.44) (1048576,2282.41) (2097152,1613.7)};
\addplot[darkpink, densely dashed, forget plot] coordinates {(32768,9.76966) (65536,5.57882) (131072,3.28086) (262144,1.98863) (524288,1.24056) (1048576,0.794513) (2097152,0.522569)};
\addplot[navy, densely dashed, forget plot] coordinates {(32768,127.821) (65536,68.9645) (131072,38.0704) (262144,21.5787) (524288,12.5932) (1048576,7.5705) (2097152,4.70533)};
\addplot[darkpink, mark=o] coordinates {(32768,0.564918) (65536,0.389733) (131072,0.271614) (262144,0.188994) (524288,0.132973) (1048576,0.0931952) (2097152,0.065533)};
\addlegendentry{8-bit SR}
\addplot[navy, mark=square] coordinates {(32768,6.24219) (65536,4.28855) (131072,2.98449) (262144,2.0931) (524288,1.46576) (1048576,1.02871) (2097152,0.728356)};
\addlegendentry{4-bit SR}
\addplot[black, mark=triangle*] coordinates {(32768,0.348316) (65536,0.241) (131072,0.169238) (262144,0.117465) (524288,0.0821395) (1048576,0.0580888) (2097152,0.0418487)};
\addlegendentry{8-bit RN}
\addlegendimage{black, densely dashed}\addlegendentry{Our bound, Eq.~\ref{eq:thm1}}
\node[anchor=north east, inner sep=1.5pt, font=\scriptsize, text=darkpink] at (axis cs:2097152,242878) {Worst case};
\node[anchor=north east, inner sep=1.5pt, font=\scriptsize, text=darkpink] at (axis cs:2097152,1290.96) {Entrywise SR};
\nextgroupplot[title={(b) HIGGS}]
\addplot[darkpink, dotted, thick, forget plot] coordinates {(32768,74224.8) (65536,65897.1) (131072,60880.7) (262144,57091.9) (524288,55723.6) (1048576,54699.1) (2097152,54090.6)};
\addplot[darkpink, dash dot, forget plot] coordinates {(32768,4294.05) (65536,2696.47) (131072,1760.05) (262144,1167.31) (524288,806.605) (1048576,559.881) (2097152,391.399)};
\addplot[darkpink, densely dashed, forget plot] coordinates {(32768,10.3878) (65536,5.35637) (131072,2.94402) (262144,1.64871) (524288,0.968493) (1048576,0.587628) (2097152,0.369276)};
\addplot[navy, densely dashed, forget plot] coordinates {(32768,121.521) (65536,57.1148) (131072,28.7826) (262144,14.6735) (524288,7.91439) (1048576,4.44154) (2097152,2.5577)};
\addplot[darkpink, mark=o] coordinates {(32768,0.299976) (65536,0.203495) (131072,0.139336) (262144,0.0965691) (524288,0.0674046) (1048576,0.0475883) (2097152,0.0337024)};
\addplot[navy, mark=square] coordinates {(32768,1.49569) (65536,0.947943) (131072,0.635831) (262144,0.428359) (524288,0.295219) (1048576,0.204915) (2097152,0.143622)};
\addplot[black, mark=triangle*] coordinates {(32768,0.347618) (65536,0.300228) (131072,0.27679) (262144,0.264797) (524288,0.255029) (1048576,0.253728) (2097152,0.251903)};
\node[anchor=north east, inner sep=1.5pt, font=\scriptsize, text=darkpink] at (axis cs:2097152,54090.6) {Worst case};
\node[anchor=north east, inner sep=1.5pt, font=\scriptsize, text=darkpink] at (axis cs:2097152,313.119) {Entrywise SR};
\end{groupplot}
\node[anchor=north] at ($(group c1r1.south west)!0.5!(group c2r1.south east)+(0,-26pt)$) {\pgfplotslegendfromname{figrowslegend}};
\end{tikzpicture}
\caption{Error of the corrected Gram matrix against the row count, with exact accumulation ($n=2{,}048$, $\lambda=10^{-3}$).
Under 8-bit SR the bound of Eq.~\ref{eq:thm1} is 8--35$\times$ the measured error and falls with it, whereas the entrywise and worst-case bounds are more than $10^4\times$ and $10^5\times$ above it.
SR: mean of eight seeds; RN: one run.}
\Description{Two log-log panels plot the error of the corrected Gram matrix against the number of rows, from 2 to the 15 to 2 to the 21, for a synthetic Gaussian problem and for HIGGS random features. The measured errors of 8-bit and 4-bit stochastic rounding fall with the rows; 8-bit round to nearest falls on the synthetic problem and stays level on HIGGS. For 8-bit stochastic rounding, the dashed bound of this paper lies about one order of magnitude above the measurements, the entrywise bound about four orders, and the worst-case bound more than five orders.}
\label{fig:rows}
\end{figure}

Standard rounding error analyses bound each operation's error by a multiple of the unit roundoff, and probabilistic ones replace the problem size in those bounds by roughly its square root~\cite{higham2002accuracy,higham2019new,connolly2021sr}.
These analyses do not say when a low-precision Gram matrix suffices or how rows change its error.
We observe that the errors under stochastic rounding (SR) average out in the computation of a Gram matrix, except along its diagonal.
The errors in a sum of $m$ products of rounded values have zero mean and grow as $\sqrt m$, while the sum grows as $m$.
On the diagonal the squared errors have a positive mean, but the conversion rounds a value $a$ to $a+e$, where $e$ is its rounding error, and subtracts $e^2$, which leaves $(a+e)^2-e^2=a^2+2ae$, an error of mean zero.

Because these errors average out, their size relative to the regularized Gram matrix falls as $m^{-1/2}$ for bounded rows at a fixed regularization parameter, so more rows can compensate for a coarser format.
In a run with exact accumulation, at $2^{21}$ Gaussian rows, 2,048 features, and a regularization parameter of $10^{-3}$, the worst-case bound on this error at 8 bits is $2.4\times10^{5}$, far above the value of 1 that a preconditioner needs.
Our bound is 0.52, and the measured error under SR is 0.066 (Fig.~\ref{fig:rows}).
Two errors do not fall with the row count.
Standard round to nearest (RN) leaves a bias, which we observe to level off on random Fourier features~\cite{rahimi2007random} of the HIGGS benchmark data set~\cite{baldi2014searching}.
A GPU's accumulation adds an error of its own, which differs between devices and must be measured.
A coarser format is also faster only when the product time it saves exceeds the cost of the solver passes it adds, so a format must be selected for each problem before the solve.

We make three contributions to solving tall least-squares problems in low precision.
\begin{enumerate}[leftmargin=*,label=\arabic*)]
\item \textbf{Moment-based error analysis.}
We analyze the error of forming a Gram matrix from rounded data and bound it by the mean, variance, and bound of each entry's rounding error, in the norm that governs its use as a preconditioner and without assuming unit roundoff.
One analysis therefore covers fixed-point, block floating-point, and floating-point formats.
Under SR, it bounds the error of a single run, not only the average error, and this bound falls as $m^{-1/2}$ (Sec.~\ref{sec:analysis}).
\item \textbf{Format selection and solver.}
The analysis yields an empirical criterion that decides, from the measured rounding variance and the spectrum of the Gram matrix, whether a format is \emph{eligible} and predicts the data passes it costs before any low-precision solve.
Our solver preconditions LSQR~\cite{paige1982lsqr} with the Cholesky factor of the selected Gram matrix, and a stopping test and a spectrum-free form of the criterion need no reference solution (Secs.~\ref{sec:criterion} and~\ref{sec:solver}).
\item \textbf{Evaluation.}
On an NVIDIA B300 and an H200 the conversions match the model, whereas both products underestimate the diagonal, and every tested eligible configuration reaches the accuracy target, an extra error of at most 1\% of the squared error that the noise in the data already causes, in at most three passes.
With at least 8,192 stored features and an eligible format, our solver is 1.21--1.26$\times$ faster than with a 16-bit Gram matrix on HIGGS on B300, up to $2.27\times$ faster on a synthetic problem at strong regularization, and 1.20--1.34$\times$ faster on H200.
Sixteen bits is faster at 2,048 features and on generated features, and sketch-and-precondition~\cite{avron2010blendenpik,meng2014lsrn} is competitive on B300 and faster on H200 (Sec.~\ref{sec:results}).
\end{enumerate}

\section{Background and Related Work}
\label{sec:background}

We use the formats FP32 and FP16~\cite{ieee754_2019}, the GPU formats BF16 and TF32~\cite{ptxisa}, the 8-bit E4M3~\cite{micikevicius2022fp8}, and the 4-bit E2M1 with one E4M3 scale per block of 16 values (4.5 bits per value), a block floating-point layout~\cite{nvfp4pretrain,ptxisa}.
E4M3 has 4 exponent bits and 3 significand bits, E2M1 has 2 and 1, BF16 keeps 7 significand bits, and TF32 keeps at least 10~\cite{ptxisa}.
RN returns the nearer representable neighbor of a value, whereas SR returns the upper one with probability equal to the value's fractional distance from the lower one, so its error has zero mean~\cite{forsythe1959,connolly2021sr,croci2022sr}.
On recent NVIDIA GPUs the instruction \texttt{cvt.rs} performs SR by adding random bits to the discarded bits~\cite{ptxisa}.

\textbf{Rounding Error Analyses.}
The standard model bounds each operation's relative error by the unit roundoff and yields bounds that grow as the problem size times the unit roundoff~\cite{higham2002accuracy}; probabilistic analyses replace that size by roughly its square root~\cite{higham2019new,higham2020sharper}, and for SR such bounds hold for any data~\cite{connolly2021sr,elarar2023variance}.
Describing rounding errors by their moments is not new.
Dithered two-bit samples give a covariance estimate with bounded error~\cite{dirksen2022covariance}, and in a concurrent preprint Sao et al.\ give an exact expected squared error for the product of two quantized factors from the variances of their entrywise errors~\cite{sao2026contraction}.
Errors-in-variables regression~\cite{fuller1987measurement} corrects a Gram matrix by subtracting the variance of errors that it never observes, whereas we subtract the squared rounding errors themselves, which the conversion observes.
Our contribution is narrower, specifically a bound in these moments for the regularized Gram matrix, whose two factors share their rounding errors, its dependence on the row count, and a selection criterion derived from it.

\textbf{Mixed-Precision Least Squares and Cholesky.}
Lower-precision factorizations precondition least-squares refinement, as a shifted Cholesky factor of the normal equations with GMRES~\cite{higham2021exploiting} or as QR factors of the augmented system in three precisions~\cite{carson2020three}.
Kulkarni, Demmel, and Grigori round to nearest the E4M3 inputs of Cholesky updates to precondition conjugate gradients~\cite{kulkarni2026adaptive}, and Ltaief et al.\ form a kernel ridge regression's distance matrix on INT8 tensor cores~\cite{ltaief2024gwas}.
Zhang et al.\ train on random Fourier features stored in low-precision fixed point and show that quantization has a negligible effect on the number of features needed when its noise is much smaller than the regularization parameter~\cite{zhang2019lprff}.
The same ratio governs our criterion, whereas we use rounded features only for a preconditioner.
These factorizations lower the precision where each entry is rounded once and its error is not averaged, and Kulkarni et al.\ adapt the precision during the factorization to meet an elementwise backward error bound.
We instead lower the precision in forming the Gram matrix, whose entries average products of independently rounded rows.
Its error therefore falls with the row count at a fixed format, provided that the rounding leaves no bias, which is the role of SR and of the diagonal correction.
The two approaches could be combined, since our Cholesky factorization runs in FP32.
The Ozaki scheme instead sums exact products of operand slices to an FP64 product~\cite{ozaki2012error,ootomo2024dgemm,mukunoki2025dgemm,schwarz2026guaranteed}, at one product per slice.
We form one low-precision product and let iterations remove a statistical error.

\textbf{Randomized Least Squares.}
Sketch-and-precondition methods factor a random sketch of the data and precondition LSQR with the factor~\cite{avron2010blendenpik,meng2014lsrn}, also on GPUs~\cite{chen2025gpu}, and lower precision has entered the sketch and its factor~\cite{ootomo2023mixed,georgiou2023mixed,carson2025mixed,jeendgar2026robustness,garrison2026mrcqr}.
These methods lower the precision of the sketch or of its factor, a matrix with a small multiple of $n$ rows that already mix the data.
We round the data themselves and accelerate the $mn^2$ product of a Gram-based solve; Sec.~\ref{sec:sketch} compares the two approaches.
Nystr\"om-preconditioned kernel solvers follow the same pattern on GPUs and on HIGGS~\cite{meanti2020kernel}.

\textbf{Accumulation in Matrix Accelerators.}
Tensor cores accumulate products in a wider format whose width, summation order, and intermediate rounding are not publicly specified~\cite{fasi2021numerical,valpey2025smt,khattak2025generalized,khattak2026accurate}, and a concurrent preprint gives an exact second-moment recurrence for summation trees under SR~\cite{sao2026reduction}.

\section{Rounding Error Analysis}
\label{sec:analysis}

We analyze how closely a Gram matrix formed from rounded data must approximate the regularized Gram matrix to serve as a preconditioner.
We derive a bound on the error of this matrix that holds for a single run, identify the errors that more rows do not remove, and give a criterion that selects a viable format before the solve.

\subsection{Problem Formulation and Error Measure}
\label{sec:problem}

Ridge regression on data $A\in\mathbb{R}^{m\times n}$ with $m\gg n$ rows and full column rank minimizes the quantity $\|Ax-b\|_2^2+\lam m\|x\|_2^2$ for a right-hand side $b$ and a regularization parameter $\lam\ge0$.
The normal equations of ridge regression are written $Gx=A^Tb$ with
\begin{equation}
G = A^TA+\lam mI = m(C+\lam I),\qquad C=A^TA/m,
\label{eq:gram}
\end{equation}
where $C$ is the Gram matrix per row.
We factor out $m$ so that $C$, its eigenvalues, and $\lambda$ do not grow with the number of rows.
Statements in terms of $C$ assume columns scaled to unit mean square, $C_{jj}=1$.
We write $\alpha=\lam_{\min}(C)+\lam$ for the smallest eigenvalue of $C+\lam I$.
A preconditioner $M$ must approximate $G$ in every direction $z$, so we measure its relative error by
\begin{equation}
\eps(M)=\max_{z\ne0}\frac{|z^T(M-G)z|}{z^TGz}=\bigl\|G^{-1/2}(M-G)\,G^{-1/2}\bigr\|_2 .
\label{eq:eps}
\end{equation}
We call $\|G^{-1/2}XG^{-1/2}\|_2$ the \emph{relative norm} of a matrix $X$, so $\eps(M)$ is the relative norm of $M-G$.
By Eq.~\ref{eq:eps}, $\eps(M)$ is the norm of the symmetric matrix $G^{-1/2}MG^{-1/2}-I$, or the largest absolute value of its eigenvalues, which confines the eigenvalues of $G^{-1/2}MG^{-1/2}$ to $[1-\eps,1+\eps]$ and makes $M$ positive definite when $\eps(M)<1$.
The preconditioned matrix then has condition number at most $(1+\eps)/(1-\eps)$, which sets the convergence rate of Krylov methods preconditioned by the Cholesky factor of $M$~\cite{saad2003iterative}.
The preconditioned stationary iteration contracts by $\eps/(1-\eps)$ per step, the largest magnitude that an eigenvalue of its iteration matrix $I-M^{-1}G$ can have, and so converges when $\eps<1/2$.
A preconditioner therefore needs only $\eps$ below a constant, not a small error in each entry.

\subsection{Rounding Model}
\label{sec:model}

Let $\hat A=A+E$ be the rounded copy, with $E=(e_{ij})$ the matrix of rounding errors.
For each rounding error we use its mean, its variance $v_{ij}$, and a bound $h_{ij}$ on its magnitude.
The bound $h_{ij}$ is the step of the format at that entry, or the width of the cell of representable numbers that encloses the entry.
Fixed-point formats have one step for all entries, block floating-point formats one per block, and floating-point formats one per exponent, so an analysis in terms of the step, without a unit roundoff, covers all three.
Finally, the rounding model requires two assumptions about the device, a GPU with its library, on which the solver runs.
\begin{enumerate}[leftmargin=*,label=$\bullet$]
\item \textbf{Conversion assumption.}
The $e_{ij}$ are independent, $\E e_{ij}=0$, $|e_{ij}|\le h_{ij}$, and no entry saturates, that is, exceeds the largest representable value of its format.
Scales may depend on $A$, and all statements are conditional on $A$.
\item \textbf{Accumulation assumption.}
The device returns the exact product of the rounded operands plus an accumulation error $\Eacc$, whose relative norm is at most $\epsacc$.
\end{enumerate}
SR of a value at fraction $\varphi$ of a cell of width $h$ makes an error of mean zero and variance $h^2\varphi(1-\varphi)\le h^2/4$, whereas RN makes a fixed error of at most $h/2$.
For a floating-point format with unit roundoff $\uf$, averaging the SR variance over a column with unit mean square gives
\begin{equation}
\omf=\frac{\uf^2}{4\ln 2}\approx0.36\,\uf^2,
\label{eq:u}
\end{equation}
if, with each entry $a$ weighted by $a^2$, the entries fall uniformly within their cells and the fractional part of $\log_2|a|$ is uniform.
Eq.~\ref{eq:u} gives $\omf=1.4\times10^{-3}$ for E4M3, with $\uf=2^{-4}$, and about $2.3\times10^{-2}$ for E2M1, with $\uf=2^{-2}$ relative to its block scale.
RN has half of $\omf$ as mean squared error, since a value placed uniformly in its cell has a mean squared RN error of $h^2/12$ against a mean SR variance of $h^2/6$.
We do not rely on Eq.~\ref{eq:u}, because the \emph{cast} (the kernel that rounds the data) measures $\omf$ directly.

\subsection{Corrected Gram Matrix Estimator}
\label{sec:estimator}

For a single entry $a$ rounded to $a+e$, subtracting $e^2$ from the square leaves $(a+e)^2-e^2=a^2+2ae$, whose error $2ae$ has mean zero.
The cast holds both $a$ and its rounded value, so it can sum the squared errors of each column.
The solver reads the rows in chunks.
For each chunk it rounds $A$ stochastically and forms the lower triangle of $\hat A^T\hat A$, the \emph{Gram product}, at $mn^2$ operations over all chunks.
The estimator $M$ is the sum of these products, with the \emph{realized} squared rounding errors of each column, $\sum_ie_{ij}^2$, subtracted from its diagonal entry and $\lam mI$ added.
We call this subtraction the \emph{diagonal correction}.
It cancels the diagonal of $E^TE$ exactly, since that diagonal is the sum of the squared errors of each column.
The error of the estimator then has three terms,
\begin{equation}
M-G = \underbrace{A^TE+E^TA}_{\text{linear in }E}+\underbrace{\operatorname{offdiag}(E^TE)}_{\text{quadratic in }E}+\,\Eacc,
\label{eq:split}
\end{equation}
where $\operatorname{offdiag}$ sets all diagonal entries to zero.
Under the conversion assumption both rounding terms have mean zero.
The linear term does because rounding is unbiased, and the quadratic term because it contains only products of distinct errors, which are independent.
The estimator therefore has mean $\E M=G+\E\Eacc$.
Without the diagonal correction the diagonal keeps the squared errors, $\E[\hat A^T\hat A]-A^TA=\operatorname{diag}_j(\sum_iv_{ij})$, a bias whose relative norm is $\omf/\alpha$ for equal variances and does not depend on $m$.

\subsection{Gram Matrix Error Bounds}
\label{sec:bound}
The linear term $A^TE$ is a sum of independent matrices of mean zero, one for each entry of $E$.
The quadratic term in Eq.~\ref{eq:split}, which we call the \emph{product term}, is a sum of the same kind with one matrix per row.
The norm of a sum of this kind concentrates at the scale of its standard deviation, so we bound two variances.
The matrix variance of a sum of independent matrices $X$ of mean zero is $\max(\|\sum\E[XX^T]\|,\|\sum\E[X^TX]\|)$, and $\sigma_{\mathrm{lin}}^2$ and $\sigma_{\mathrm{prod}}^2$ denote the matrix variances of the linear and product terms, each scaled by $G^{-1/2}$ on both sides.
If $\bar v$ bounds every variance, $v_{ij}\le\bar v$, and the columns have unit mean square, then
\begin{equation}
\sigma_{\mathrm{lin}}^2\le\frac{\bar v}m\max\Bigl(T_\lam,\frac{d_{\mathrm{eff}}}{\alpha}\Bigr),\qquad
\sigma_{\mathrm{prod}}^2\le\frac{\bar v^2}{m\alpha}\Bigl(T_\lam+\frac1\alpha\Bigr),
\label{eq:cor1}
\end{equation}
with $T_\lam=\operatorname{tr}((C+\lam I)^{-1})$ the trace of the regularized inverse and $d_{\mathrm{eff}}=\operatorname{tr}(C(C+\lam I)^{-1})\le n$ the effective dimension.
Both bounds follow from the second moments of the summands.
For the linear term these moments add over the entries to at most $\bar v\operatorname{tr}(G^{-1})$ and $\bar v\operatorname{tr}(G^{-1}A^TA)\,\|G^{-1}\|$, the two arguments of the maximum.
For the product term, let $e$ be the errors of one row, $Z=\operatorname{offdiag}(ee^T)$, and $V$ the diagonal matrix of the variances of $e$.
Because the errors of a row are independent with mean zero, only products in which each error appears twice survive the expectation, which gives $\E[ZG^{-1}Z]\preceq\operatorname{tr}(G^{-1}V)\,V+VG^{-1}V$.
The bound on $\sigma_{\mathrm{prod}}^2$ then follows from $\operatorname{tr}(G^{-1}V)\le\bar vT_\lam/m$ and $\|G^{-1}\|=1/(m\alpha)$.

\textbf{Error Bound.}
The matrix Bernstein inequality~\cite{tropp2012user} turns the two variances above into a bound on the error of a single run.
Under both assumptions, with probability at least $1-\delta$, the corrected Gram matrix satisfies
\begin{equation}
\eps(M)\le\sqrt{2\Lambda}\,\bigl(2\sigma_{\mathrm{lin}}+\sigma_{\mathrm{prod}}\bigr)+\tfrac23\Lambda\,\bigl(2L_{\mathrm{lin}}+L_{\mathrm{prod}}\bigr)+\epsacc ,
\label{eq:thm1}
\end{equation}
where $\Lambda=\log(4n/\delta)$ and $L_{\mathrm{lin}}$ and $L_{\mathrm{prod}}$ bound the norm of each summand of the two sums.
The first term carries the standard deviations of the two sums, with the linear one counted twice for $A^TE$ and its transpose.
The second term covers the largest single summand, and the third is the bound of the accumulation assumption.

Suppose that $n$, $\delta$, and $\lam>0$ are fixed and that entries and steps stay bounded as rows are added, $|a_{ij}|\le\bar a$ and $h_{ij}\le\bar h$.
The rounding terms of Eq.~\ref{eq:thm1} are then $O(m^{-1/2})$, whereas the bound gives no decay with the row count for the accumulation error.
The rate holds because every row, multiplied by $G^{-1/2}$, then has squared norm at most $\bar a^2n/(m\lam)$.
The summand bounds $L_{\mathrm{lin}}$ and $L_{\mathrm{prod}}$ therefore fall as $1/m$, and $\sigma_{\mathrm{lin}}$ and $\sigma_{\mathrm{prod}}$ fall as $m^{-1/2}$, with $\bar v\le\bar h^2$ ($\bar h^2/4$ under SR).
Without a bound on the rows, a single row that holds a fixed share of a column's energy keeps this squared norm of order one.

\textbf{Rows and Precision.}
One significand bit fewer multiplies the variance by four (Eq.~\ref{eq:u}).
By Eq.~\ref{eq:cor1} the linear term scales as $\sqrt{\bar v/m}$ and the product term as $\bar v/\sqrt m$.
At a fixed spectrum and regularization parameter, recovering the same leading error then takes four times the rows where the linear term dominates and sixteen times where the product term does.

\textbf{Predicted Rounding Error.}
To select a format we keep only the leading terms of Eq.~\ref{eq:thm1}.
The \emph{predicted rounding error} is $\hat\eps=2\bar\sigma_{\mathrm{lin}}+\bar\sigma_{\mathrm{prod}}$, with $\bar\sigma_{\mathrm{lin}}$ and $\bar\sigma_{\mathrm{prod}}$ the square roots of the bounds of Eq.~\ref{eq:cor1}.
In place of $\bar v$ these bounds take the measured $\omf$, the mean over columns $j$ of $\sum_iv_{ij}/(A^TA)_{jj}$ from one cast.
The predicted rounding error omits $L_{\mathrm{lin}}$, $L_{\mathrm{prod}}$, and the factor $\sqrt{2\Lambda}$, which is 5.2 at $n=8{,}192$ and $\delta=0.05$.

\textbf{Exact-Accumulation Study.}
With exact accumulation, we test the bound of Eq.~\ref{eq:thm1} and its dependence on the row count (Fig.~\ref{fig:rows}), and the predicted rounding error.
The study uses the Gaussian rows of the synthetic problem and random Fourier features of HIGGS (Sec.~\ref{sec:protocol}), at $\lam=3\times10^{-2}$ and $10^{-3}$.
Under SR the mean error over eight seeds falls with fitted exponents of $-0.51$ to $-0.56$ at 8 and 4 bits on both problems, which supports the rate.
The bound of Eq.~\ref{eq:thm1} at $\delta=0.05$ holds in every SR run.
It is loose at few rows, where at $\lam=10^{-3}$ it is up to 20 times the mean error on the synthetic problem and 81 times on HIGGS, both at 4 bits.
Under RN the error falls as under SR on the synthetic problem, whereas on HIGGS at $\lam=10^{-3}$ it stays between 0.25 and 0.28 from $2^{17}$ rows on, the persistent bias that Sec.~\ref{sec:no-average} describes.
The predicted rounding error underestimates the mean error by up to $1.24\times$ for 4-bit SR at $\lam=10^{-3}$ on the synthetic problem, where the Gram matrix is not positive definite for some seed up to $2^{20}$ rows.
For 8-bit SR on HIGGS at $\lam=3\times10^{-2}$ it underestimates by up to $1.4\times$.
For 8-bit SR the figure adds a worst-case bound over all errors within the steps $h_{ij}$ (dotted) and an entrywise bound under the conversion assumption from Hoeffding's inequality~\cite{hoeffding1963probability} and a union bound (dash-dotted).
No bound that holds for all errors within the steps can lie below the error of round toward zero, which respects the steps and is 1.86 on the synthetic problem at $\lam=10^{-3}$ and $2^{21}$ rows.

\subsection{Persistent Rounding and Accumulation Errors}
\label{sec:no-average}

Under RN with fixed scales the rounding error is a fixed function of the row, so repeating a row repeats its error.
Consider independent, identically distributed rows with finite second moments, exact accumulation, and $\lam>0$.
By the law of large numbers, $(M-G)/m$ then tends to the mean error of one corrected row and not to zero, and $\eps(M)$ tends to a limit that is positive unless that mean vanishes.
A nonzero mean error per corrected row therefore persists as the row count grows.
With scales fitted to a chunk or a block, the same holds for independent blocks in place of rows.

\textbf{Finite Random-Bit Bias.}
With the 16 random bits per entry of our cast, each error has a mean toward zero smaller than $2^{-16}h_{ij}$~\cite{elarar2025limited}.
To first order this bias adds to $\eps$ at most $2^{-15}\sqrt{n/\alpha}$ times the root of the mean squared step.

A device's product can also underestimate the entries of the Gram matrix.
Suppose that the device returns every diagonal entry of $P=\hat A^T\hat A$ low by the same fraction $\theta$, and its other entries exactly.
The perturbation of $M$ is then $-\theta\operatorname{diag}(P)$, which lies between two multiples of the identity, and since $\|G^{-1}\|_2=1/(m\alpha)$ its relative norm satisfies
\begin{equation}
\frac{\theta\min_jP_{jj}}{m\alpha}\le\bigl\|G^{-1/2}\,\theta\operatorname{diag}(P)\,G^{-1/2}\bigr\|_2\le\frac{\theta\max_jP_{jj}}{m\alpha}.
\label{eq:acc}
\end{equation}
With unit mean square and equal variances, $P_{jj}/m$ is $1+\omf$ up to a fluctuation of relative order $m^{-1/2}$ for bounded entries and steps.
The perturbation therefore has relative size about $\theta(1+\omf)/\alpha$, independently of $m$.
The selection criterion uses this value, with $\theta$ the measured mean relative underestimation of the diagonal (Sec.~\ref{sec:criterion}).
This value is the size of a perturbation and not a lower bound on the total error.
The perturbation is opposite in sign to the bias of an uncorrected diagonal, so the perturbation and the bias can partly cancel.
Accumulating the diagonal in FP64 during the cast, $P_{jj}=\sum_i\hat a_{ij}^2$, removes this perturbation without changing the estimator.
We call this accumulation the \emph{FP64 diagonal}.
If the off-diagonal entries are underestimated as well, by fractions that differ, the perturbation can be up to $n$ times larger, whereas a common fraction on every entry has a relative norm of about $\theta$.

\subsection{Format Selection and Predicted Pass Counts}
\label{sec:criterion}

To choose a format before the solve, we combine the predicted rounding error with the accuracy that the solve requires and the cost of an iteration.
We measure an iterate $x$ by $s(x)=\|x-x_{64}\|_G^2/(d_{\mathrm{eff}}\eta^2)$, with $\|z\|_G^2=z^TGz$, $x_{64}$ the solution computed in FP64, and $\eta^2$ its residual variance.
Under homoscedastic noise the statistical error of $x_{64}$ has expected squared $G$-norm $d_{\mathrm{eff}}\eta^2$, so at the target $s\le0.01$ the squared $G$-norm distance to the FP64 solution is at most 1\% of this noise scale, or 10\% in norm.
The ridge bias is not counted.
We use LSQR~\cite{paige1982lsqr}, preconditioned on the right by $R^{-1}$, with $R$ the Cholesky factor of $M=R^TR$.
LSQR starts from the \emph{direct fit} $x_0$, the solution of the rounded normal equations $Mx_0=\hat A^T\hat b$.
It minimizes $s$ over a Krylov space that contains the iterates of the preconditioned stationary iteration, so each LSQR iterate is at least as accurate as the stationary iterate of the same index.
By the bounds of Sec.~\ref{sec:problem} the $G$-norm error of the stationary iteration contracts by $\eps/(1-\eps)$ per step.
Because $s$ is a squared norm, $s_k\le(\eps/(1-\eps))^{2k}s_0$ for LSQR iterate $k$.
One \emph{data pass} applies $A$ and then $A^T$.
Starting LSQR from $x_0$ takes one pass and each iteration one more, so iterate $k$ costs $k+1$ passes.

\begin{figure}[tbp]
\Description{Log-log plot of the rows per feature needed for eligibility against r, the rounding variance per unit of regularization, with one rising curve, two dashed asymptotes of slopes one and two, and four marked points at about 3.7, 99, 229, and 16,400 rows per feature.}
\centering
\begin{tikzpicture}
\begin{axis}[
  width=\figw, height=2.13in,
  xmode=log, ymode=log, xmin=1e-2, xmax=1e2, ymin=1, ymax=3e5,
  ytick={1,1e1,1e2,1e3,1e4,1e5},
  axis x line*=bottom, axis y line*=left,
  xlabel={$r=\omf/\lam$}, ylabel={Rows per feature needed},
  tick label style={font=\footnotesize}, label style={font=\footnotesize}, clip=true,
  legend style={font=\scriptsize, draw=none, fill=none, at={(0.02,1.0)}, anchor=north west, row sep=-2pt}, legend cell align={left},
]
\addplot[black!50, densely dashed, domain=-2:2, samples=2, forget plot] ({10^x},{64*10^x});
\addplot[black!50, densely dashed, domain=-2:2, samples=2, forget plot] ({10^x},{16*(10^x)^2});
\addplot[darkpink, very thick, domain=-2:2, samples=80, forget plot] ({10^x},{16*(2*sqrt(10^x)+10^x)^2});
\addplot[only marks, mark=*, mark size=2pt, darkpink] coordinates {(0.046963,3.6922)};
\addlegendentry{8 bits, $\lam=3\times10^{-2}$}
\addplot[only marks, mark=*, mark size=2pt, darkpink, mark options={fill=white}] coordinates {(1.4089,228.95)};
\addlegendentry{8 bits, $\lam=10^{-3}$}
\addplot[only marks, mark=square*, mark size=1.9pt, darkpink] coordinates {(0.7514,98.81)};
\addlegendentry{4 bits, $\lam=3\times10^{-2}$}
\addplot[only marks, mark=square*, mark size=1.9pt, darkpink, mark options={fill=white}] coordinates {(22.542,16423)};
\addlegendentry{4 bits, $\lam=10^{-3}$}
\node[font=\scriptsize, text=black!65, anchor=east] at (axis cs:95,230) {linear term, $\propto r$};
\node[font=\scriptsize, text=black!65, anchor=west] at (axis cs:0.9,3.2) {product term, $\propto r^2$};
\end{axis}
\end{tikzpicture}
\caption{Rows per feature at which a format becomes eligible under the spectrum-free form of Eq.~\ref{eq:closed}.
The need grows as $r$ where the linear term dominates and as $r^2$ where the product term does (dashed).
Under Eq.~\ref{eq:u}, one significand bit fewer raises the rows needed by a factor of 4 to 16.
Points use the $\omf$ of Eq.~\ref{eq:u}.}
\label{fig:rowsneeded}
\end{figure}
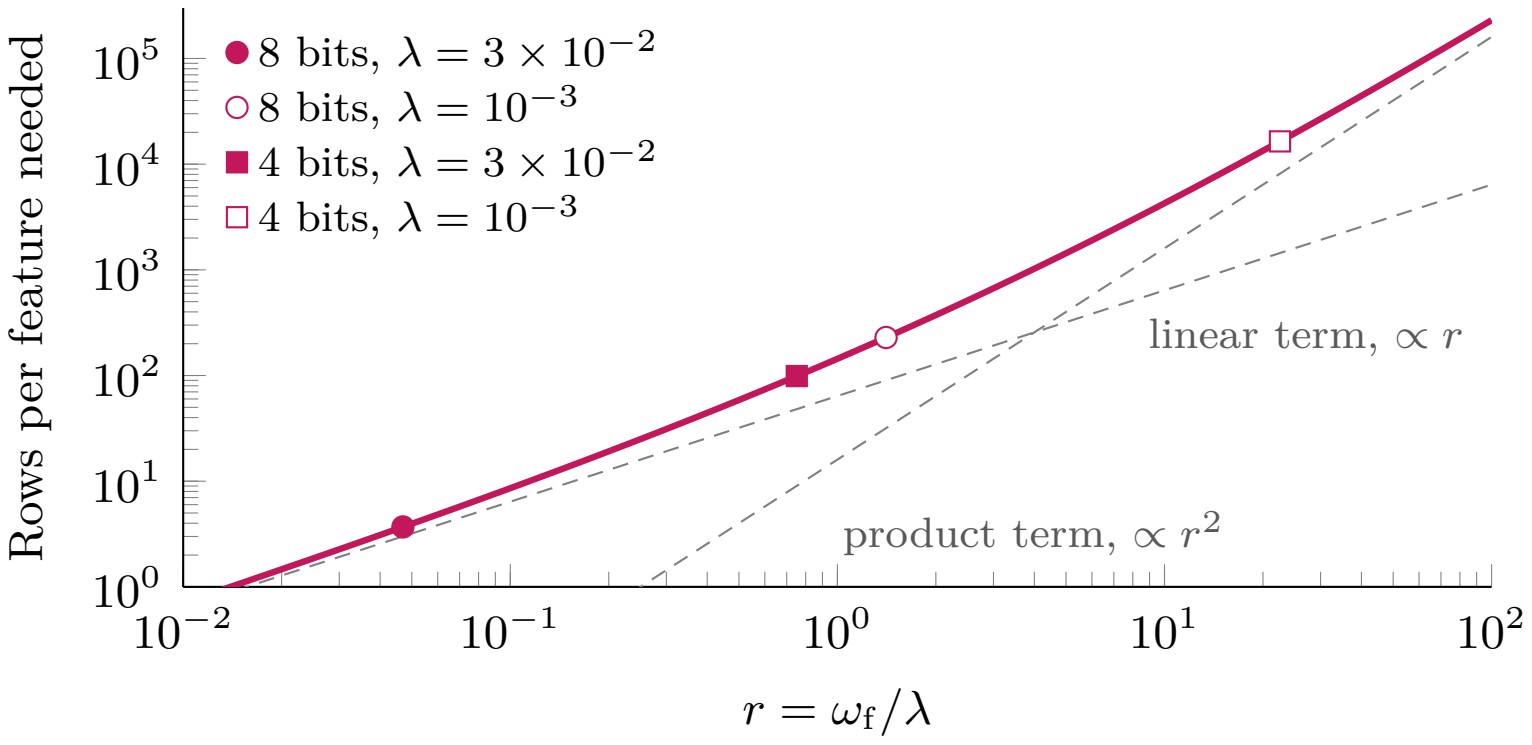

\textbf{Selection Criterion.}
The criterion is empirical, a prediction tested on the devices rather than a certificate from Eq.~\ref{eq:thm1}.
Where no chunk length brings the relative Frobenius error of the device's product to $10^{-5}$, the criterion adds to the predicted rounding error an estimate $\epsacchat$ of the term $\epsacc$ of Eq.~\ref{eq:thm1}.
This estimate is the measured relative norm of the accumulation error where a measurement exists, and otherwise $\epsacchat=|\theta|(1+\omf)/\alpha$, which is intended for weakly correlated features.
Elsewhere, as on B300, $\epsacchat=0$.
A low-precision format is \emph{eligible} if the \emph{predicted total Gram error} $\hat\eps+\epsacchat$ is at most 0.25.
At this threshold the criterion predicts a contraction factor of at most $1/3$, at least a ninefold reduction in $s$ per iteration.
The accuracy $s_0$ of the direct fit is predicted by a first-order expansion of the fit in the rounding errors, evaluated on a sample of 4,096 rows.
For an eligible format the criterion predicts no pass over the data if $s_0\le0.01$, and otherwise $k+1$ passes, with $k$ the smallest count for which
\begin{equation}
s_0\,\Bigl(\frac{\hat\eps+\epsacchat}{1-\hat\eps-\epsacchat}\Bigr)^{2k}\le0.01,
\label{eq:sweeps}
\end{equation}
where the factor in parentheses is the contraction factor at the predicted total Gram error.
The extra pass computes the residual of $x_0$.
Where more than one format is eligible, the criterion \emph{selects} the one with the smallest time predicted by the cost model of Sec.~\ref{sec:solver} from stage times measured on the device.
The inputs $\lam_{\min}(C)$, $T_\lam$, and $d_{\mathrm{eff}}$ are spectral quantities of the full data.
Secs.~\ref{sec:criterion-results} and~\ref{sec:time} take them from an FP64 reference, the Gram matrix and the solution $x_{64}$ computed in FP64.

\textbf{Spectrum-Free Form.}
A production solver has no FP64 reference.
The bounds $T_\lam\le n/\lam$, $d_{\mathrm{eff}}\le n$, and $1/\alpha\le1/\lam$ in Eq.~\ref{eq:cor1} remove the spectrum from the predicted rounding error and can only raise it, which gives the more cautious \emph{spectrum-free form}
\begin{equation}
\hat\eps=\Bigl(2\sqrt r+r\sqrt{1+\tfrac1n}\Bigr)\sqrt{\frac nm},\qquad r=\frac{\omf}{\lam}.
\label{eq:closed}
\end{equation}
The predicted rounding error then depends on two ratios.
More rows reduce the features per row, $n/m$, and more bits or a larger $\lam$ reduce the rounding variance per unit of regularization, $r$.
Up to the factor $\sqrt{1+1/n}$, a format is eligible when $m/n\ge16(2\sqrt r+r)^2$, which at $\lam=10^{-3}$ and the $\omf$ of Eq.~\ref{eq:u} is about 230 rows per feature at 8 bits and about 16,000 at 4 bits.
Fig.~\ref{fig:rowsneeded} draws this condition.
For small $r$ the linear term dominates and the rows needed grow in proportion to $r$, whereas for large $r$ the product term dominates and they grow as $r^2$.

\section{Mixed-Precision LSQR Solver}
\label{sec:solver}

Our solver, \emph{SRGE} (SR Gram estimator), turns the estimator of Sec.~\ref{sec:estimator} into Algorithm~\ref{alg:solver}.
It forms $M$ from one stochastically rounded copy of the data, factors $M$ in FP32, and preconditions LSQR~\cite{paige1982lsqr} on the original data with the Cholesky factor.
Rows arrive in chunks of $c$ rows, which are either stored as FP16 or generated in FP32 from raw inputs, as random features are.

\begin{algorithm}[tbp]
\caption{Least squares from a stochastically rounded Gram matrix.}
\label{alg:solver}
\small
\begin{algorithmic}[1]
\REQUIRE rows $[A\ b]$, regularization $\lambda$, format, chunk length $c$, data passes $t$
\STATE $P \leftarrow 0$ (FP32); $\hat v \leftarrow 0$ (FP64)
\FOR{each chunk $\mathcal I$ of $c$ rows}
\STATE $[\hat A_{\mathcal I}\ \hat b_{\mathcal I}] \leftarrow$ stochastic rounding of $[A_{\mathcal I}\ b_{\mathcal I}]$ after scaling
\STATE $\hat v_j \leftarrow \hat v_j + \sum_{i\in\mathcal I} e_{ij}^2$ for every column $j$, in the same pass
\STATE $P \leftarrow P\, +$ lower block triangle of $[\hat A_{\mathcal I}\ \hat b_{\mathcal I}]^{\mathsf T}\hat A_{\mathcal I}$, scales undone
\ENDFOR
\STATE $M \leftarrow \operatorname{sym}(P_{AA}) - \operatorname{diag}(\hat v) + \lambda m I$
\STATE $R \leftarrow \operatorname{chol}(M)$ in FP32, $M=R^{\mathsf T}R$; stop if it fails
\STATE $x_0 \leftarrow R^{-1} R^{-\mathsf T} P_{Ab}$ \hfill (direct fit)
\STATE $x \leftarrow$ LSQR on $\bigl[\begin{smallmatrix} A \\ \sqrt{\lambda m} I\end{smallmatrix}\bigr]$ and $\bigl[\begin{smallmatrix} b \\ 0\end{smallmatrix}\bigr]$, right preconditioner $R^{-1}$, from $x_0$, for $t$ data passes
\RETURN $x$
\end{algorithmic}
\end{algorithm}

\paragraph{Scaling and Rounding}
The cast scales and rounds each chunk.
At 8 bits (E4M3) each column of a chunk receives a power-of-two scale, and at 4 bits (E2M1) each block of 16 rows of a column receives its E4M3 scale.
These scales prevent saturation in both formats.
Each entry receives 16 random bits from the counter-based generator Philox~\cite{salmon2011philox}, indexed by row and column, so every entry has its own bits regardless of the chunk length.
The cast also sums the realized squared errors $\hat v_j$ and, to measure $\omf$, the rounding variance per column.
Both sums run within the cast, so the correction costs no extra pass.
In timed runs it sums the variance on the first chunk only, a sample that keeps the cost of measuring $\omf$ small.

\paragraph{Gram Product and Diagonal Correction}
NVIDIA's cuBLASLt library forms the lower block triangle of $[\hat A\ \hat b]^{\mathsf T}\hat A$, with FP32 output.
The Gram matrix is symmetric, so the blocks above the diagonal are not computed.
The square block $P_{AA}$ of this triangle accumulates $\hat A^{\mathsf T}\hat A$, and its last row, $P_{Ab}$, accumulates $\hat A^{\mathsf T}\hat b$.
At 4 bits the block scales are operands of the product, whereas at 8 bits the column scales are undone after it.
We then copy the lower triangle to the upper ($\operatorname{sym}$) and subtract $\hat v$ from the diagonal in FP64.

\paragraph{Factorization and Iteration}
cuSOLVER factors $M$, and we count a failed factorization as a failure of the solver on that problem.
LSQR stores its vectors in FP32 and accumulates its products and scalars in FP64.
Each iteration applies $R^{-1}$ and $R^{-\mathsf T}$ by triangular solves and makes one data pass over the unrounded rows.
The rounded copy therefore enters only through $R$ and $x_0$, so rounding changes the number of passes and not the solution to which LSQR converges.

\paragraph{Variants}
A \emph{variant} of the solver changes its rounding mode, format, or diagonal.
The \emph{FP64-diagonal variant} accumulates the corrected diagonal of $M$, $\sum_i\hat a_{ij}^2-\hat v_j$, in FP64 within the cast.
The estimator is unchanged in exact arithmetic, but its diagonal stays out of the device's accumulation (Eq.~\ref{eq:acc}).

\paragraph{Cost Model}
Let $\tau$ be the time of one data pass.
A low-precision Gram matrix is faster than a 16-bit one when the product time it saves, in units of $\tau$, exceeds the passes it adds (Secs.~\ref{sec:time} and~\ref{sec:sketch}).

\begin{table}[tbp]
\centering
\caption{Test problems. The synthetic problem varies the regularization and the feature count, and HIGGS, with features stored or generated in every pass, is the application case. $^{a}$Stored features on B300 only (memory).}
\label{tab:problems}
\footnotesize
\setlength{\tabcolsep}{2pt}
\begin{tabular*}{\tabw}{@{\extracolsep{\fill}}llll@{}}
\toprule
Problem & Features $n$ & Rows $m$ & $\lambda$ \\
\midrule
Synthetic, strong & 2,048; 8,192; 16,384 & $2^{21}$ & $3\times10^{-2}$ \\
Synthetic, moderate & 2,048; 8,192; 16,384 & $2^{21}$ & $10^{-3}$ \\
Synthetic, weak & 2,048; 8,192; 16,384 & $2^{21}$ & $10^{-5}$ \\
HIGGS, 2M rows & 8,192 & $2^{21}$ & $10^{-3}$ \\
HIGGS, 8M rows$^{a}$ & 8,192 & $2^{23}$ & $10^{-4}$ \\
Turbulence & 2,048 & $2^{21}$ & $10^{-5}$ \\
\bottomrule
\end{tabular*}
\end{table}

\paragraph{Running Without a Reference}
Without the FP64 reference, the solver selects the format by the spectrum-free form of Eq.~\ref{eq:closed}.
Where that form finds no eligible format, a \emph{pilot} computation estimates the spectrum from a Gram matrix of the first $4n$ rows, and if no format is eligible then either, the solver uses 16 bits.
The \emph{stopping test} replaces each quantity of $s$ that needs the reference by one that the solver has, and ends LSQR at the first iterate $k$ with
\begin{equation}
\hat s_k=\frac{\zeta_k}{\hat d\,\hat\eta_k^2}\le0.008,
\label{eq:stop}
\end{equation}
or after 13 passes.
The numerator $\zeta_k=\|R^{-T}(A^Tb-Gx_k)\|^2$ is the squared norm of the preconditioned normal-equations residual, which LSQR tracks.
The estimate $\hat d$ stands in for $d_{\mathrm{eff}}=n-\lam m\operatorname{tr}(G^{-1})$, with $M$ in place of $G$ and a randomized estimate of the trace, and $\hat\eta_k^2=\|b-Ax_k\|^2/(m-\hat d)$ is the residual variance of the iterate.
By the bounds of Sec.~\ref{sec:problem}, $(1-\eps)\,\zeta_k\le\|x_k-x_{64}\|_G^2\le(1+\eps)\,\zeta_k$.
With $\eps(M)\le0.25$ a passed test therefore gives $\|x_k-x_{64}\|_G^2\le0.01\,\hat d\,\hat\eta_k^2$, since $1.25\times0.008=0.01$.
This is the target with the estimated denominator in place of $d_{\mathrm{eff}}\eta^2$, and no bound covers that estimate.

\section{Experimental Setup}
\label{sec:protocol}

We run the experiments on one NVIDIA B300 and one H200 (CUDA 13.2 and 13.4), and the reference-free experiment on a second B300.
On B300 the cast uses the hardware's SR conversion instruction~\cite{ptxisa}, whereas H200 has neither that instruction nor an E2M1 product in its library, so only the 8-bit solver runs there.
Its cast is untuned software that reproduces B300's codes bit for bit from the same random words.
The two devices therefore produce the same rounded data, and their results differ through their products.
Both GPUs run at or near their power limits of 1,100~W and 500~W.
The power cap is active in 12\%--14\% of the 0.5~s samples of B300's timed runs and in 78\% of H200's, and we report times without correcting for it.

\paragraph{Test Problems}
Each test problem of Tab.~\ref{tab:problems} has one response.
The \emph{synthetic problem} varies the regularization (\emph{strong}, \emph{moderate}, and \emph{weak}) and the number of features with all else fixed.
Its rows are Gaussian, with a covariance whose eigenvalues are log-spaced from 1 to $10^{-6}$ before it is rescaled to unit diagonal, and its response has a coefficient of determination of 0.9.
The \emph{HIGGS problem} is the case that the method targets, a kernel approximation with far more rows than features.
It maps the inputs of HIGGS~\cite{baldi2014searching} to standardized random Fourier features~\cite{rahimi2007random} and predicts the standardized label.
The features are either \emph{stored} or \emph{generated} anew in every pass, and generation makes a pass costly.
The \emph{turbulence problem} has strongly correlated features.
It predicts the vorticity at a point of a two-dimensional simulation from the surrounding $32\times32$ patches at the two previous steps.
The regularization parameters of the HIGGS and turbulence problems minimize the validation error of the FP64 solution.

\paragraph{Solver Configurations}
Every variant of our solver and every other method runs on every test problem that fits in memory, except the FP64-diagonal variant, whose problems are listed below.
Besides SRGE, the configurations fall into three groups, the baselines, the sketch, and the variants of our solver.
SRGE is Algorithm~\ref{alg:solver} at 4 bits ($c = 65{,}536$) or 8 bits ($c = 16{,}384$).
\emph{Baselines} differ from SRGE only in the Gram matrix.
They form it from an RN \emph{BF16} copy, from the \emph{FP16} rows in place, or with the library's \emph{TF32} or \emph{FP32} product.
The \emph{sketch} is sketch-and-precondition with a sparse sign sketch~\cite{clarkson2013low,meng2013low} of $4n$, $8n$, or $12n$ rows and 1 or 8 nonzeros per data row.
The sketch is factored by FP32 QR or Cholesky or by a TF32 product and Cholesky.
LSQR starts from the sketch-and-solve solution, which is much more accurate than a zero start~\cite{meier2024sketch}.
For the sketch, the time before LSQR starts counts the sketch, its factorization, and this start.
The variants each change one component of our estimator.
\emph{Uncorrected RN} rounds to nearest without the diagonal correction, and \emph{corrected RN} rounds to nearest with our scales and the diagonal correction, both at 8 and 4 bits with a software cast.
The FP64-diagonal variant runs for SRGE and the 16- and 32-bit baselines at moderate and weak regularization with $n \le 8{,}192$ and on the turbulence problem, and for SRGE on every problem of H200.
For each baseline we report its fastest configuration that meets the target, which for 16 bits includes the FP64-diagonal variant, a choice made after the runs that favors the baseline.

\paragraph{Accuracy Target and Timing}
A timed run spans from the stored rows or raw inputs on the device to the solution, with every cast included and the device synchronized at both ends.
We report medians of five timed rounds (two for FP32) after one warm-up, with the configurations in shuffled order, and randomized configurations use three seeds for accuracy and the first for timing.
Each timed run performs exactly $t^{\star}$ passes, the count of the first iterate that meets the target $s \le 0.01$ in an untimed run of 12 LSQR iterations ($t^{\star}=0$ if the direct fit meets the target).
Runtimes are therefore compared at a common accuracy.
Configurations that do not reach the target are timed to the limit of 13 passes.
The pass count $t^{\star}$ comes from the FP64 reference, which a user would not have, and Sec.~\ref{sec:noref} replaces it by the stopping test.
The criterion, with and without its accumulation term, its threshold of 0.25, and the accuracy target were fixed before any low-precision solve on each device, and the threshold of the stopping test before the experiments that use it.

\section{Experimental Results}
\label{sec:results}
\begin{table}[tbp]
\centering
\caption{The device's product limits the estimator. On B300 the underestimation $\theta$ of the diagonal grows with the rows $c$ summed per call, and H200's 8-bit product has the largest. The FP64 diagonal reduces that product's measured error from 0.61 to 0.043 at $\lambda = 10^{-3}$. Gaussian rows ($n = 2{,}048$, $m = 2^{21}$); meas., est.: relative norm of the product's error, measured and estimated (Sec.~\ref{sec:no-average}).}
\label{tab:accum}
\centering\footnotesize\setlength{\tabcolsep}{3.2pt}
\begin{tabular*}{\tabw}{@{\extracolsep{\fill}}llrrrrrr@{}}
\toprule
 & & & & \multicolumn{2}{c}{$\lambda = 10^{-3}$} & \multicolumn{2}{c}{$\lambda = 10^{-5}$}\\
\cmidrule(lr){5-6}\cmidrule(l){7-8}
Device & Format & $c$ & $\theta$ & meas. & est. & meas. & est.\\
\midrule
B300 & E2M1 & 65{,}536 & $1.7\mathrm{e}{-6}$ & 0.00268 & 0.00169 & 0.0831 & 0.072\\
 & E4M3 & 16{,}384 & $9.3\mathrm{e}{-6}$ & 0.00877 & 0.00914 & 0.294 & 0.389\\
 & BF16 & 4{,}096 & $9.4\mathrm{e}{-6}$ & 0.00624 & 0.00923 & 0.234 & 0.393\\
 & BF16 & 65{,}536 & $2.6\mathrm{e}{-5}$ & 0.0247 & 0.0255 & 0.832 & 1.09\\
 & TF32 & 65{,}536 & $9.4\mathrm{e}{-5}$ & 0.0835 & 0.0931 & 2.73 & 3.96\\
\midrule
H200 & E4M3 & 16{,}384 & $6.6\mathrm{e}{-4}$ & 0.609 & 0.647 & 25.9 & 27.5\\
 & E4M3, FP64 diag. & 16{,}384 & -- & 0.0427 & -- & 1.71 & --\\
 & BF16 & 4{,}096 & $8.3\mathrm{e}{-6}$ & 0.00601 & 0.00821 & 0.211 & 0.349\\
 & TF32 & 65{,}536 & $7.8\mathrm{e}{-5}$ & 0.0907 & 0.0768 & 2.62 & 3.27\\
\bottomrule
\end{tabular*}
\end{table}

We first test the two device assumptions of Sec.~\ref{sec:model}.
Both GPUs implement the SR that the analysis assumes on the inputs we tested, and both underestimate the diagonal of the Gram product.
On H200, where the underestimation costs passes, the FP64 diagonal removes most of it.

Each cast agrees bit for bit with a software model of SR that uses the same random bits, on about one million values per format.
The conditional mean of each cast is therefore that of the model, whose bias from finite random bits Sec.~\ref{sec:no-average} bounds, whereas independence rests on the random number generator.
The measured rounding variance $\omf$ is within 1\% of Eq.~\ref{eq:u} at 8 bits and from 2\% below it to 19\% above it at 4 bits, where the block scales follow the block maxima.

We measure the error of the product of one call by the Frobenius norm of its difference from an FP64 product of the same operands, relative to the norm of that product.
On B300 this error grows with the number $c$ of rows summed per call, for E4M3 from $1.1\times10^{-6}$ at 4,096 rows to $8.1\times10^{-5}$ at 262,144, and every diagonal entry is low by a mean relative underestimation $\theta$ that also grows with $c$ (Tab.~\ref{tab:accum}).
We use the longest chunks with an error of at most $10^{-5}$, at which $\theta$ adds at most 0.009 to $\eps$ at moderate regularization with 2,048 features.
The baselines depend on the chunk length as well.
On stored HIGGS features at 2 million rows, FP16 needs no pass with chunks of 16,384 rows and two with 65,536, and TF32 needs none and three.

On H200 the 8-bit product instead underestimates by a fixed amount, mostly on the diagonal.
Its error per call is $3.2\times10^{-4}$ to $3.5\times10^{-4}$ at every chunk length and in the two cuBLASLt versions we tested, so no chunk length brings it to $10^{-5}$.
The diagonal of the accumulated Gram matrix is low by $\theta = 6.6\times10^{-4}$, and the relative Frobenius error of that matrix is $2.5\times10^{-4}$, against $3.7\times10^{-5}$ for its off-diagonal part alone.
H200's 16-bit and TF32 products match B300's, so the underestimation is specific to its 8-bit product, and on H200 we also run the FP64-diagonal variant.
In the relative norm of Sec.~\ref{sec:problem}, the error of H200's 8-bit product alone is 0.61 at moderate regularization, which the FP64 diagonal lowers to 0.043 (Tab.~\ref{tab:accum}).

The estimate $\theta(1+\omf)/\alpha$ approximates the measured accumulation error on weakly correlated rows only.
The measured error is 0.60--1.59 times the estimate on the Gaussian rows of Tab.~\ref{tab:accum} and 0.21--11 times on the strongly correlated turbulence problem, as can happen when off-diagonal entries are underestimated as well.
On 131,072 Gaussian rows the mean error $\eps(M)$ of B300's corrected Gram matrix is within 0.2\% of that of the exact-accumulation study, and H200's at 8 bits is 12\% above it.
The casts therefore behave as the conversion assumption requires on the tested inputs, whereas the products depart from exact accumulation in the way that Eq.~\ref{eq:acc} describes.
The criterion accordingly carries the accumulation term on H200 and omits it on B300.

\subsection{Accuracy of Format Selection}
\label{sec:criterion-results}

\begin{figure}[tbp]
\Description{Scatter plot of data passes against the predicted total Gram error on a logarithmic axis from 0.01 to 10, with a dashed vertical line at 0.25. Left of the line, every filled mark lies at two or three passes and at or below its hollow predicted mark. Right of the line, filled marks lie between two and eleven passes or on a top row marked with a cross for not met.}
\centering
\begin{tikzpicture}
\begin{axis}[
  width=\figw, height=2.20in,
  xmode=log, xmin=0.008, xmax=10, ymin=0, ymax=15,
  ytick={2,4,6,8,10,12,14}, yticklabels={2,4,6,8,10,12,\ding{55}},
  axis x line*=bottom, axis y line*=left,
  xlabel={$\hat\eps+\epsacchat$ (log)}, ylabel={Data passes},
  tick label style={font=\footnotesize}, label style={font=\footnotesize},
  legend style={font=\footnotesize, draw=none, fill=none, at={(0.02,0.92)}, anchor=north west, legend columns=1},  legend cell align={left}, clip=false,
]
\draw[black!60, dashed] (axis cs:0.25,0) -- (axis cs:0.25,15);
\node[anchor=east, inner sep=2.5pt, font=\scriptsize, text=black!60] at (axis cs:0.25,12.4) {Eligible};
\node[anchor=west, inner sep=2.5pt, font=\scriptsize, text=black!60] at (axis cs:0.25,12.4) {Ineligible};
\draw[darkpink, very thin] (axis cs:0.11452,2) -- (axis cs:0.11452,3);
\draw[darkpink, very thin] (axis cs:0.17125,2) -- (axis cs:0.17125,3);
\draw[darkpink, very thin] (axis cs:0.16197,2) -- (axis cs:0.16197,3);
\draw[darkpink, very thin] (axis cs:0.2422,3) -- (axis cs:0.2422,4);
\draw[darkpink, very thin] (axis cs:0.090905,2) -- (axis cs:0.090905,3);
\draw[navy, very thin] (axis cs:0.21572,2) -- (axis cs:0.21572,3);
\draw[navy, very thin] (axis cs:0.1283,2) -- (axis cs:0.1283,3);
\addplot[only marks, darkpink, mark=o, mark size=3pt, forget plot] coordinates {(0.11452,3) (0.022407,2) (0.17125,3) (0.16197,3) (0.031692,2) (0.2422,4) (0.057255,2) (0.011202,2) (0.085641,2) (0.13491,2) (0.107,2) (0.13492,2) (0.10701,2)};
\addplot[only marks, darkpink, mark=*, mark size=1.5pt, mark options={fill=darkpink}, forget plot] coordinates {(0.11452,2) (0.022407,2) (1.2522,14) (0.17125,2) (2.0812,14) (0.16197,2) (0.031692,2) (1.7711,14) (0.2422,3) (2.9509,14) (0.057255,2) (0.011202,2) (0.62628,7) (0.085641,2) (1.0412,14) (4.415,14) (0.81926,5) (0.13491,2) (0.66382,4) (0.107,2) (0.82032,5) (0.13492,2) (0.66469,4) (0.10701,2)};
\addplot[only marks, navy, mark=square, mark size=3pt, forget plot] coordinates {(0.044262,2) (0.053563,2) (0.031852,2)};
\addplot[only marks, navy, mark=square*, mark size=1.5pt, mark options={fill=navy}, forget plot] coordinates {(0.044262,2) (0.8183,5) (0.053563,2) (0.88977,5) (0.031852,2) (0.69423,5) (0.5657,3) (0.56571,3) (1.0579,4)};
\addplot[only marks, darkpink, mark=triangle, mark size=3pt, forget plot] coordinates {(0.090905,3)};
\addplot[only marks, darkpink, mark=triangle*, mark size=1.5pt, mark options={fill=darkpink}, forget plot] coordinates {(0.090905,2) (1.1943,11)};
\addplot[only marks, navy, mark=triangle, mark size=3pt, forget plot] coordinates {(0.024035,2) (0.21572,3) (0.033447,2) (0.012725,2) (0.1283,3)};
\addplot[only marks, navy, mark=triangle*, mark size=1.5pt, mark options={fill=navy}, forget plot] coordinates {(0.024035,2) (0.21572,2) (3.7906,14) (0.033447,2) (0.28913,3) (4.6906,14) (0.012725,2) (0.1283,2) (2.7515,6) (0.57328,2) (0.5733,2) (0.63501,3)};
\addlegendimage{only marks, darkpink, mark=*, mark size=1.5pt, mark options={fill=darkpink}}\addlegendentry{B300}
\addlegendimage{only marks, navy, mark=square*, mark size=1.5pt, mark options={fill=navy}}\addlegendentry{H200}
\addlegendimage{only marks, black, mark=triangle*, mark size=1.5pt}\addlegendentry{FP64 diagonal}
\addlegendimage{only marks, black, mark=o, mark size=3pt}\addlegendentry{predicted}
\end{axis}
\end{tikzpicture}
\caption{Every tested eligible configuration (left of the dashed threshold, 0.25) reaches the target in at most three passes and never in more than predicted.
Measured passes (filled; largest of three seeds) and predicted passes (hollow) against the predicted total Gram error, for SRGE and its FP64-diagonal variant on both GPUs.
\ding{55}: not met within 13 passes.}
\label{fig:criterion}
\end{figure}
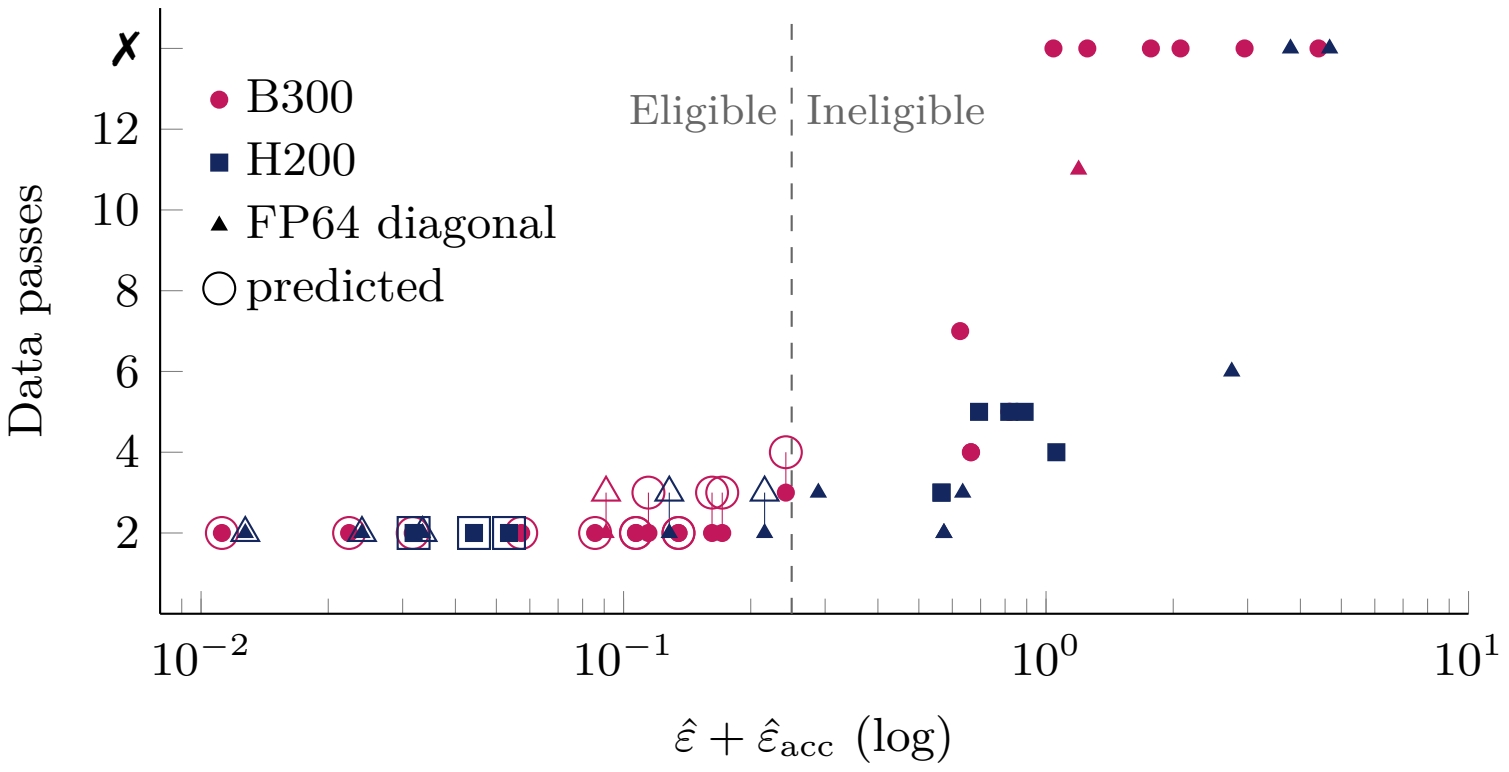

With the accumulation term in place on H200, every eligible configuration reaches the accuracy target in every seed on both GPUs, in at most three passes and never in more than predicted (Fig.~\ref{fig:criterion}).
On the HIGGS problems, at the timed pass count, the test mean squared error of SRGE's configurations differs from that of the FP64 solution by at most $2.6\times10^{-5}$ in absolute terms.
The validation mean squared error is 0.78 on the standardized label, so meeting the target also keeps the application's error at its FP64 level.

The criterion also excludes configurations that fail.
No variant of SRGE is eligible at weak regularization or on the turbulence problem.
Apart from the FP64-diagonal variant at weak regularization with 2,048 features, no SR variant meets the target there.
Neither does the 4-bit variant at moderate regularization with 8,192 features, where $\hat\eps=1.25$.
The predicted rounding error accounts for the failures at weak regularization, where the rounding variance at 8 bits is 141 times the regularization parameter and Eq.~\ref{eq:closed} gives $\hat\eps\approx5$ at 2,048 features.
The threshold $\hat\eps\le0.25$ is cautious rather than sharp.
Beyond $1/2$ the factor $\eps/(1-\eps)$ exceeds one and the bound predicts no contraction, yet LSQR converges for any positive definite $M$, only at a rate that the criterion does not predict.
On HIGGS, B300's 4-bit variant is not eligible but meets the target in 4 or 5 passes.
The 4-bit variant at moderate regularization with 2,048 features and the 8-bit FP64-diagonal variant at weak regularization also reach the target within the pass limit, in 6 to 11 passes on the two GPUs.
On HIGGS the threshold therefore excludes B300's 4-bit variant, trading some speed (371.6 against 413.4~ms at 8 million rows) for the absence of eligible formats that miss the target.

\begin{table}[tbp]
\caption{SRGE is up to 2.27$\times$ faster than 16 bits on B300 and 1.34$\times$ on H200 with at least 8,192 stored features (upper block for each device), whereas 16 bits is faster at 2,048 features and on generated features (lower block). ms (p): time to the target and data passes; ratio columns: the baseline's fastest time over SRGE's (ms), with ratios only for FP32; vs 16 bits: 16-bit time over the FP64-diagonal variant's.}
\label{tab:time}
\centering\footnotesize\setlength{\tabcolsep}{3pt}
\begin{tabular*}{\textwidth}{@{\extracolsep{\fill}}lrrrrrr@{}}
\toprule
B300 & & SRGE & \multicolumn{4}{c}{Time relative to SRGE (ms)}\\
\cmidrule(l){4-7}
Problem & $n$ & ms (p) & 16 bits & TF32 & FP32 & Sketch\\
\midrule
Synthetic, strong & 8{,}192 & 75.5 (2)\rlap{$^{a}$} & 1.69 (127.9) & 3.39 (255.8) & 33.53 & 1.17 (88.7)\\
Synthetic, moderate & 8{,}192 & 112.1 (2) & 1.31 (147.2) & 2.39 (267.5) & 22.58 & 0.82 (92.1)\\
Synthetic, strong & 16{,}384 & 226.3 (2)\rlap{$^{a}$} & 2.27 (513.2) & 4.07 (920.6) & 41.15 & 1.05 (236.7)\\
Synthetic, moderate & 16{,}384 & 394.5 (3) & 1.40 (553.1) & 2.43 (958.0) & 23.61 & 0.65 (257.9)\\
HIGGS stored, 2M rows & 8{,}192 & 106.4 (2) & 1.21 (129.0) & 2.44 (259.0) & 23.93 & 1.13 (120.7)\\
HIGGS stored, 8M rows$^{b}$ & 8{,}192 & 413.4 (2) & 1.26 (521.9) & 2.58 (1{,}066) & 24.52 & 1.19 (492.6)\rlap{$^{c}$}\\
\midrule
Synthetic, strong & 2{,}048 & 15.9 (2)\rlap{$^{a}$} & 0.56 (8.9) & 1.99 (31.6) & 13.37 & --\\
Synthetic, moderate & 2{,}048 & 20.3 (2) & 0.70 (14.1) & 2.01 (40.8) & 10.52 & --\\
HIGGS generated, 2M rows & 8{,}192 & 300.6 (2) & 0.63 (190.2) & 1.05 (314.5) & 8.70 & --\\
HIGGS generated, 8M rows & 8{,}192 & 1{,}168 (2) & 0.63 (741.6) & 1.11 (1{,}297) & 8.93 & --\\
\bottomrule
\end{tabular*}

\medskip
\begin{tabular*}{\textwidth}{@{\extracolsep{\fill}}lrrrrrrrr@{}}
\toprule
H200 & & SRGE & \multicolumn{4}{c}{Time relative to SRGE (ms)} & \multicolumn{2}{c}{FP64 diagonal}\\
\cmidrule(lr){4-7}\cmidrule(l){8-9}
Problem & $n$ & ms (p) & 16 bits & TF32 & FP32 & Sketch & ms (p) & vs 16 bits\\
\midrule
Synthetic, strong & 8{,}192 & 265.5 (2) & 1.20 (317.7) & 2.17 (577.3) & 13.26 & 0.62 (164.4) & 270.2 (2) & 1.18\\
Synthetic, moderate & 8{,}192 & 326.8 (5) & 1.10 (360.3) & 1.90 (621.3) & 10.77 & 0.53 (173.6) & 288.7 (2) & 1.25\\
Synthetic, strong & 16{,}384 & 924.0 (2) & 1.34 (1{,}239) & 2.29 (2{,}118) & 15.06 & 0.47 (430.5) & 929.8 (2) & 1.33\\
Synthetic, moderate & 16{,}384 & 1{,}061 (5) & 1.23 (1{,}310) & 2.07 (2{,}200) & 13.06 & 0.44 (466.8) & 983.8 (3) & 1.33\\
HIGGS stored, 2M rows & 8{,}192 & 287.5 (3) & 1.09 (314.3) & 1.98 (569.6) & 12.20 & 0.74 (213.3) & 278.5 (2) & 1.13\\
HIGGS stored, 8M rows$^{b}$ & 8{,}192 & -- & -- & -- & -- & -- & -- & --\\
\midrule
Synthetic, strong & 2{,}048 & 36.3 (2) & 0.57 (20.6) & 1.30 (47.3) & 6.75 & -- & 36.9 (2) & 0.56\\
Synthetic, moderate & 2{,}048 & 51.6 (5) & 0.56 (29.0) & 1.13 (58.3) & 4.67 & -- & 37.4 (2) & 0.78\\
HIGGS generated, 2M rows & 8{,}192 & 652.2 (3) & 0.59 (387.0) & 0.99 (648.1) & 5.72 & -- & 538.8 (2) & 0.72\\
HIGGS generated, 8M rows & 8{,}192 & 3{,}012 (4) & 0.51 (1{,}551) & 0.86 (2{,}594) & 4.99 & -- & 2{,}564 (3) & 0.60\\
\bottomrule
\end{tabular*}
\par\smallskip\raggedright
$^{a}$E2M1, others E4M3.\quad $^{b}$B300 only.\quad $^{c}$FP32 Cholesky factor.
\end{table}

\begin{figure}[tbp]
\Description{Scatter plot of the data passes SRGE adds against the setup time it saves divided by the time per data pass, for every problem of the time-to-target table on both devices, with the line y = x; points with at least 8,192 stored features lie below the line, those at 2,048 features and on generated features above it.}
\centering
\begin{tikzpicture}
\begin{axis}[
  width=\figw, height=1.83in,
  xmin=-2, xmax=18, ymin=0, ymax=6,
  xtick={0,4,8,12,16}, ytick={0,2,4,6},
  axis x line*=bottom, axis y line*=left,
  xlabel={Setup time saved / time per data pass},
  ylabel={Data passes added},
  tick label style={font=\footnotesize}, label style={font=\footnotesize},
  legend style={font=\footnotesize, draw=none, fill=none, at={(0.99,0.99)}, anchor=north east, legend columns=1},
  legend cell align={left}, every axis plot/.append style={mark size=1.8pt}, clip=false,
]
\fill[gray!15] (axis cs:-2,0) -- (axis cs:0,0) -- (axis cs:6,6) -- (axis cs:-2,6) -- cycle;
\addplot[black, thin, forget plot] coordinates {(0,0) (6,6)};
\addplot[black!60, very thin, forget plot] coordinates {(4.1229,2) (0.5267,2)};
\addplot[black!60, very thin, forget plot] coordinates {(4.5955,2) (0.5772,2)};
\addplot[black!60, very thin, forget plot] coordinates {(4.4665,3) (0.6030,3)};
\addplot[only marks, darkpink, mark=*, mark options={fill=darkpink}] coordinates {(6.9986,2) (16.1534,2) (-0.1100,2)};
\addlegendentry{B300, 4 bits}
\addplot[only marks, darkpink, mark=o] coordinates {(5.3374,2) (10.8238,3) (4.1229,2) (4.5955,2) (0.1509,2) (0.5267,2) (0.5772,2)};
\addlegendentry{B300, 8 bits}
\addplot[only marks, navy, mark=square] coordinates {(4.9333,2) (6.9002,5) (10.1913,2) (9.1602,3) (4.4665,3) (-1.2544,2) (0.3142,5) (0.6030,3) (0.7470,4)};
\addlegendentry{H200, 8 bits}
\node[anchor=south, inner sep=2.5pt, font=\scriptsize] at (axis cs:4.1229,2) {stored};
\node[anchor=south, inner sep=2.5pt, font=\scriptsize] at (axis cs:0.5267,2) {generated};
\node[anchor=north west, inner sep=2pt, font=\scriptsize] at (axis cs:-2,6) {16 bits faster};
\node[anchor=south east, inner sep=2pt, font=\scriptsize] at (axis cs:18,0) {SRGE faster};
\end{axis}
\end{tikzpicture}
\caption{SRGE is faster than 16 bits where the setup time it saves, in passes, exceeds the passes it adds (below the line), which separates the two blocks of Tab.~\ref{tab:time}.
One point per problem and device (circles B300, squares H200; filled 4 bits, open 8 bits); lines join stored and generated HIGGS.
Saving: $(T_{16}-T_{\mathrm{ours}})/\tau$ plus the added passes.}
\label{fig:breakeven}
\end{figure}
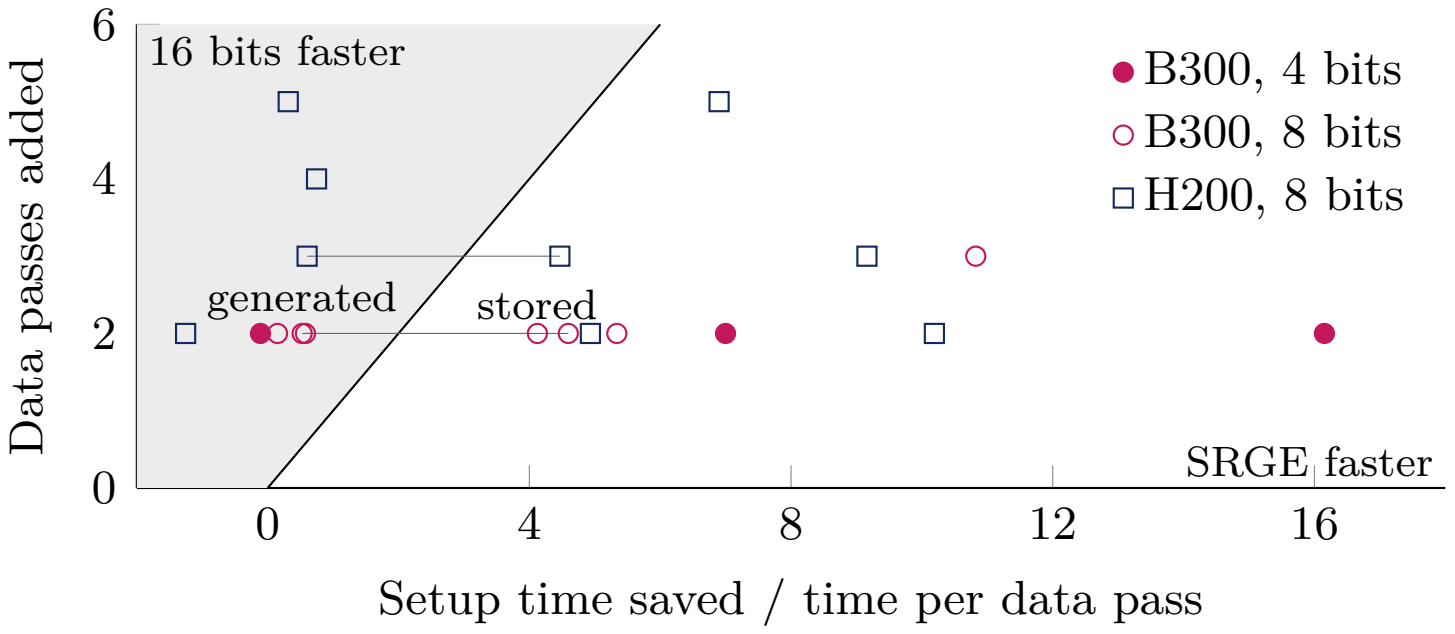

On B300 the criterion predicts the passes to within one and never too few.
The measured count is 2 in every problem with an eligible format except moderate regularization with 16,384 features, which needs 3 where 4 were predicted.
With B300's accumulation estimate of 0.011 added to its predicted rounding error of 0.242, that configuration would exceed the threshold ($\hat\eps+\epsacchat=0.253$).
The configuration is thus eligible only because B300's criterion omits the accumulation term, and it meets the target one pass sooner than predicted.

On H200 the accumulation term decides eligibility.
H200's predicted rounding errors match B300's to six digits, so without the term the criterion would predict too few passes at moderate regularization (5 measured against 2--4) and on HIGGS (3--4 against 2).
With the term, $\epsacchat$ = 0.43--0.95, our 8-bit variant is not eligible in exactly these problems, whereas at strong regularization, with $\epsacchat$ = 0.02, it is eligible and needs the predicted 2 passes.
The FP64-diagonal variant is eligible instead at moderate regularization with 2,048 and 8,192 features ($\epsacchat$ = 0.04), and meets the target in 2 passes against 3 predicted.
The accumulation term therefore marks the problems in which H200's product, rather than the rounding, sets the pass count, consistent with Eq.~\ref{eq:acc}.
These passes are a cost that the 16-bit and TF32 baselines avoid, since their direct fits usually meet the target with none.

\subsection{Time to Accuracy}
\label{sec:time}

A low-precision product shortens the solve where the Gram product dominates it and a format is eligible (Tab.~\ref{tab:time}, Fig.~\ref{fig:breakeven}).
With at least 8,192 stored features, SRGE reaches the target up to 2.27$\times$ faster than the fastest 16-bit baseline on B300 and up to 1.34$\times$ faster on H200.
The end-to-end speedup is smaller than the gain of the product alone because SRGE trades a faster product for data passes.
SRGE is 8.7--41$\times$ faster than FP32 on B300 and 4.7--15$\times$ faster on H200, including the problems in which 16 bits is faster, since the FP32 Gram product alone takes at least four times as long as SRGE's whole solve.

\paragraph{Runtime Breakdown}
\label{sec:stages}

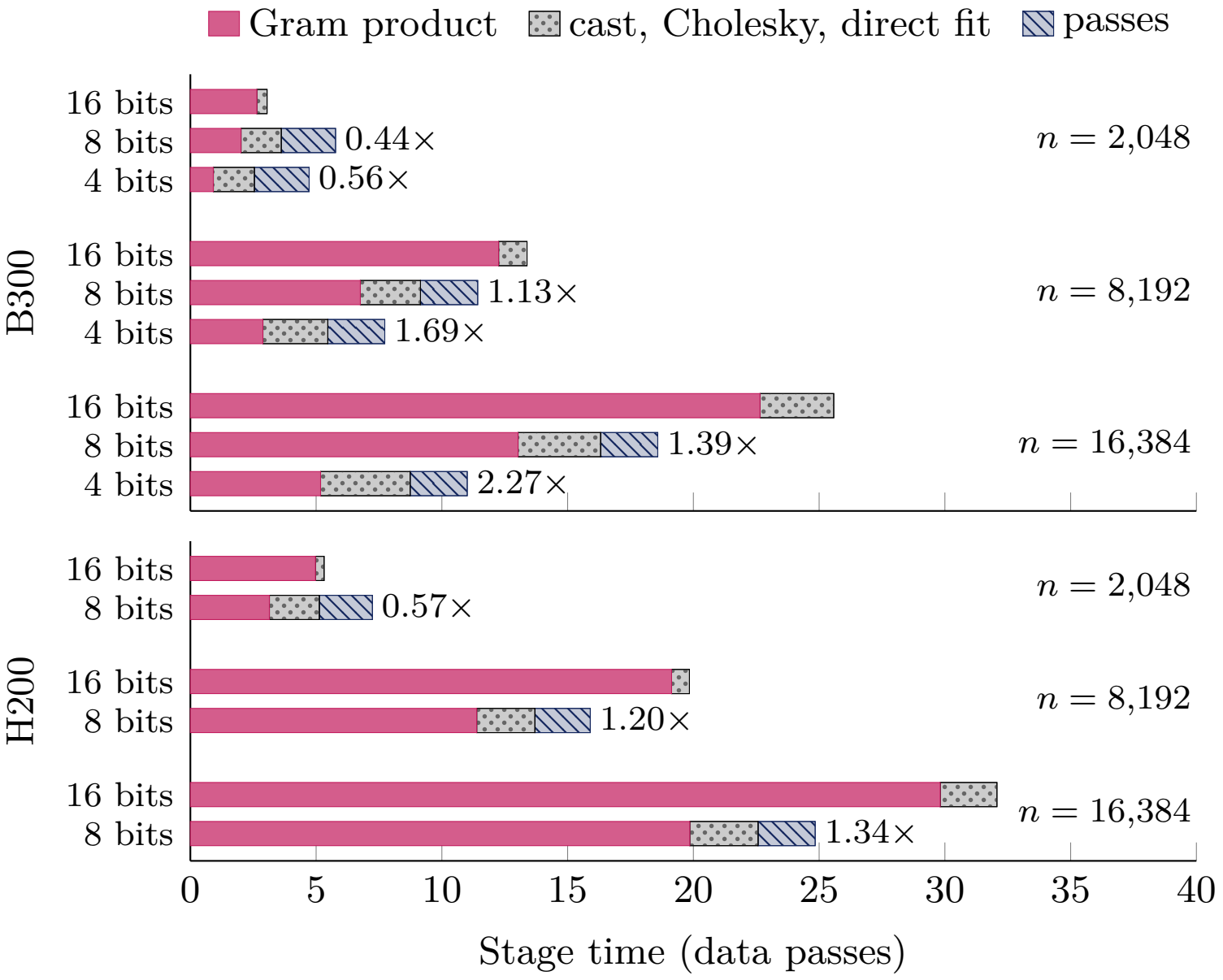
\begin{figure}[tbp]
\Description{Two panels of horizontal stacked bars, one per device, with three feature counts each, of each format's stage times in data passes, divided into Gram product, other setup, and passes, with the end-to-end speedup over 16 bits printed at the end of the 4-bit and 8-bit bars.}
\centering
\begin{tikzpicture}
\begin{groupplot}[
  group style={group size=1 by 2, vertical sep=7pt, x descriptions at=edge bottom},
  xbar stacked, scale only axis, width=0.80\figw, /pgf/bar width=5.61pt,
  y dir=reverse, xmin=0, xmax=40,
  axis x line*=bottom, axis y line*=left, ytick style={draw=none},
  tick label style={font=\scriptsize}, label style={font=\footnotesize}, xticklabel style={font=\footnotesize},
  legend image code/.code={\draw[#1] (0cm,-0.08cm) rectangle (0.25cm,0.12cm);},
  clip=false,
]
\nextgroupplot[height=101.14pt, ymin=-0.7, ymax=10.5, ytick={0.0,1.0,2.0,3.9,4.9,5.9,7.8,8.8,9.8}, yticklabels={16 bits,8 bits,4 bits,16 bits,8 bits,4 bits,16 bits,8 bits,4 bits}, ylabel={B300}, legend style={at={(0.5,1.03)}, anchor=south, legend columns=3, font=\footnotesize, draw=none, /tikz/every even column/.append style={column sep=5pt}}]
\addplot[fill=darkpink!70, draw=darkpink, line width=0.2pt] coordinates {(2.6453,0.0) (2.0132,1.0) (0.9127,2.0) (12.2562,3.9) (6.7583,4.9) (2.8837,5.9) (22.6504,7.8) (13.0293,8.8) (5.1771,9.8)};
\addlegendentry{Gram product}
\addplot[fill=gray!40, draw=black, postaction={pattern=crosshatch dots, pattern color=black!60}, line width=0.2pt] coordinates {(0.4046,0.0) (1.6010,1.0) (1.6322,2.0) (1.1295,3.9) (2.3912,4.9) (2.5813,5.9) (2.9308,7.8) (3.2829,8.8) (3.5606,9.8)};
\addlegendentry{cast, Cholesky, direct fit}
\addplot[fill=navy!25, draw=navy, postaction={pattern=north west lines, pattern color=navy}, line width=0.2pt] coordinates {(0.0000,0.0) (2.1597,1.0) (2.1786,2.0) (0.0000,3.9) (2.2756,4.9) (2.2649,5.9) (0.0000,7.8) (2.2724,8.8) (2.2715,9.8)};
\addlegendentry{passes}
\node[anchor=west, inner sep=2pt, font=\scriptsize] at (axis cs:5.7739,1.0) {0.44$\times$};
\node[anchor=west, inner sep=2pt, font=\scriptsize] at (axis cs:4.7235,2.0) {0.56$\times$};
\node[anchor=east, inner sep=1pt, font=\scriptsize] at (axis cs:40,1.00) {$n=2{,}048$};
\node[anchor=west, inner sep=2pt, font=\scriptsize] at (axis cs:11.4251,4.9) {1.13$\times$};
\node[anchor=west, inner sep=2pt, font=\scriptsize] at (axis cs:7.7299,5.9) {1.69$\times$};
\node[anchor=east, inner sep=1pt, font=\scriptsize] at (axis cs:40,4.90) {$n=8{,}192$};
\node[anchor=west, inner sep=2pt, font=\scriptsize] at (axis cs:18.5847,8.8) {1.39$\times$};
\node[anchor=west, inner sep=2pt, font=\scriptsize] at (axis cs:11.0091,9.8) {2.27$\times$};
\node[anchor=east, inner sep=1pt, font=\scriptsize] at (axis cs:40,8.80) {$n=16{,}384$};
\nextgroupplot[height=74.05pt, ymin=-0.7, ymax=7.5, ytick={0.0,1.0,2.9,3.9,5.8,6.8}, yticklabels={16 bits,8 bits,16 bits,8 bits,16 bits,8 bits}, ylabel={H200}, xlabel={Stage time (data passes)}]
\addplot[fill=darkpink!70, draw=darkpink, line width=0.2pt] coordinates {(4.9732,0.0) (3.1424,1.0) (19.1340,2.9) (11.3863,3.9) (29.8136,5.8) (19.8575,6.8)};
\addplot[fill=gray!40, draw=black, postaction={pattern=crosshatch dots, pattern color=black!60}, line width=0.2pt] coordinates {(0.3449,0.0) (1.9841,1.0) (0.7098,2.9) (2.3125,3.9) (2.2569,5.8) (2.7137,6.8)};
\addplot[fill=navy!25, draw=navy, postaction={pattern=north west lines, pattern color=navy}, line width=0.2pt] coordinates {(0.0000,0.0) (2.1126,1.0) (0.0000,2.9) (2.2023,3.9) (0.0000,5.8) (2.2726,6.8)};
\node[anchor=west, inner sep=2pt, font=\scriptsize] at (axis cs:7.2391,1.0) {0.57$\times$};
\node[anchor=east, inner sep=1pt, font=\scriptsize] at (axis cs:40,0.50) {$n=2{,}048$};
\node[anchor=west, inner sep=2pt, font=\scriptsize] at (axis cs:15.9011,3.9) {1.20$\times$};
\node[anchor=east, inner sep=1pt, font=\scriptsize] at (axis cs:40,3.40) {$n=8{,}192$};
\node[anchor=west, inner sep=2pt, font=\scriptsize] at (axis cs:24.8438,6.8) {1.34$\times$};
\node[anchor=east, inner sep=1pt, font=\scriptsize] at (axis cs:40,6.30) {$n=16{,}384$};
\end{groupplot}
\end{tikzpicture}
\caption{In units of the data pass, the 16-bit Gram product grows from 3 to 23 passes with the feature count on B300, whereas the 4-bit product grows from 1 to 5, so its saving outgrows the two passes that SRGE adds.
Stage times at strong regularization divided by the time of one data pass on the same device at the same feature count; numbers: end-to-end speedup over the fastest 16-bit baseline.
H200 has no 4-bit product.}
\label{fig:stages}
\end{figure}

We measure the stages in data passes (Fig.~\ref{fig:stages}).
The device fixes the cost of a pass.
On stored rows a pass reads the data twice, and with at least 8,192 features it reads them at 6.6--6.8~TB/s on B300, against 6.98~TB/s measured for reading its memory.
Per row, the Gram product costs $O(n^2)$, whereas the cast and each pass cost $O(n)$, so the product grows in units of the pass as $n$ grows.
On B300 the 16-bit product costs 3, 12, and 23 passes with 2,048, 8,192, and 16,384 features, whereas the 4-bit product costs about 1, 3, and 5.
At strong regularization the 16-bit baseline meets the target with its direct fit, whereas SRGE adds two passes and a slower cast.
SRGE is therefore slower with 2,048 features, where the 4-bit product saves under two passes, and faster with 8,192 or more, where it saves at least nine.

Once the product is cheap, the rest of the solve limits the speedup.
On B300 the 16-bit product is 87\%--92\% of that baseline's stage sum, whereas the 4-bit product is under half of ours at every feature count.
With 16,384 features the passes and the remaining setup take about half of SRGE's time, so a product of no cost would leave SRGE $4.2\times$ faster than 16 bits there, against the $2.27\times$ measured.
At 8,192 features, B300's Gram product is $3.85\times$ faster than BF16 at 4 bits and $1.83\times$ at 8 bits, whereas H200's 8-bit product is $1.61\times$ faster.
At 4 bits, B300's gain grows from $3.07\times$ at 2,048 features to $4.29\times$ at 16,384.
Fig.~\ref{fig:stages} shows separately timed stages; their sum can overstate the end-to-end time of the 16-bit and TF32 baselines, which is as low as 0.85 (B300) and 0.75 (H200) of the sum.

\paragraph{Format and Device}
On B300 the speedup follows the eligible format.
Four bits, eligible only at strong regularization, gives 1.69--2.27$\times$, whereas 8 bits, at moderate regularization and on stored HIGGS features, gives 1.21--1.40$\times$.
On H200 the 8-bit product is up to 80\% of our time, and with 16,384 features it still costs 20 passes against 30 at 16 bits.
It therefore saves 10 passes where B300's 4-bit product saves 17, and H200's speedup is the smaller one.
H200's accumulation error also narrows where the criterion admits a format.
SRGE is eligible only at strong regularization, and at moderate regularization only the FP64-diagonal variant is, with up to 8,192 features.
Where it is not eligible, SRGE still reaches the target 1.09--1.23$\times$ faster than 16 bits with at least 8,192 stored features, but the criterion does not select it.

\paragraph{Where 16 Bits Is Faster}
With 2,048 features and on generated features, 16 bits is faster (time ratios of 0.51--0.70).
On generated features, where every pass regenerates the rows, one pass on B300 at 2 million rows costs 74.9~ms, whereas replacing the BF16 product by our 8-bit product saves 54.4~ms.

\paragraph{Run-to-Run Variation}
The five timed rounds of a configuration range over 0.2\%--10\% of their median on B300 and 0.4\%--14\% on H200.
Only the H200 margins of $1.10\times$ and $1.09\times$ lie inside this variation.

\subsection{Comparison with Sketch-and-Precondition}
\label{sec:sketch}

Sketch-and-precondition~\cite{rokhlin2008fast,avron2010blendenpik,meng2014lsrn} also reads the rows once before iterating, but it factors a small random sketch rather than the Gram matrix and so avoids the product that SRGE accelerates.
With the implementations we tested, the two are competitive on B300 (Tab.~\ref{tab:time}).
SRGE is faster at strong regularization and on stored HIGGS features, where the sketch takes 1.05--1.19 times the time of SRGE.
The sketch is faster at moderate regularization, where only 8 bits is eligible and the sketch takes 0.65--0.82 times the time of SRGE.
The sketch is competitive there only through a TF32 product for its factor; without this factor it is 1.19--2.25$\times$ slower than SRGE, and the factor fails at weak regularization and on the turbulence problem.
In its setup neither implementation reads the rows at the device's read rate, which the passes nearly reach, and with both at that rate the stage times put the sketch at 0.93--1.06 times the time of SRGE in the four problems in which SRGE is faster.
On H200, whose 8-bit product gains less, the sketch takes 0.44--0.74 times the time of SRGE in every test problem.
Tab.~\ref{tab:time} uses the FP64 reference for the spectral inputs and the pass counts.
Tab.~\ref{tab:noref} times format selection and stopping without that reference on B300.

\subsection{Format Selection}
\label{sec:noref}

On B300, SRGE keeps a 1.28--2.15$\times$ speedup over 16 bits in all four problems where the spectrum-free form of Eq.~\ref{eq:closed} selects its format, with no FP64 reference for the spectrum or the pass count.
Where a pilot must estimate the spectrum instead, its cost usually erases the gain (Tab.~\ref{tab:noref}).
The stopping test ends all 234 device runs at or below the target.

\paragraph{Exact Accumulation}
With exact accumulation, on fresh rows of the synthetic and HIGGS problems, the stopping test ends every run with $\eps(M)\le0.25$ at or below the target.
Above 0.25 the test never stops short of the target, but at weak regularization it can fail to stop within 13 passes.

\paragraph{Device Experiment}
On seven B300 test problems we then time the solver end to end without a reference.
The solver measures $\omf$ on the first chunk, tests 4 bits and then 8 bits with the spectrum-free form, runs the pilot if neither is eligible, and ends LSQR by the stopping test.
We compare it with the variant that the criterion selects with the reference, stopped at the reference pass count $t^{\star}$, and with the fastest 16-bit baseline under both stopping rules.
We test three pilots (Tab.~\ref{tab:noref}).
The first forms its Gram matrix by the TF32 product, estimates $T_\lam$ and $d_{\mathrm{eff}}$ with random probes, and estimates $\lam_{\min}(C)$ by block inverse iteration with a fixed number of steps, 1,391 or, in the \emph{short pilot}, 12.
Where the FP32 Cholesky factorization of this matrix, with $\lam I$ added, fails, the pilot does not factor and the solver uses 16 bits.
The second, the \emph{FP32 pilot}, forms the matrix by the FP32 product and takes $\alpha=\lam$, its smallest possible value.
The third adds 12 steps of the inverse iteration to the second and takes $\alpha=\max(0,l-\|r\|)+\lam$, with $l$ the smallest Ritz value and $r$ its residual, which estimates $\lam_{\min}(C)$ and does not bound it.
The second and third were developed on these problems after the first.
A negative $\hat d$ would let the stopping test pass wrongly; these runs do not check for it, and $\hat d$ is positive throughout ($\hat d/n\ge0.43$).
The experiment uses a second B300 with the same library versions, fresh rows of the synthetic problem, and the same HIGGS data.

\begin{table}[tbp]
\centering
\caption{Without a reference, SRGE keeps its speedup over 16 bits where the spectrum-free form selects the format (test), whereas a pilot keeps one in only one problem. Time of the fastest 16-bit baseline over SRGE's, both under the stopping test and both at the reference pass count $t^{\star}$, there with the variant selected with the reference.}
\label{tab:noref}
\footnotesize
\setlength{\tabcolsep}{2pt}
\begin{tabular*}{\tabw}{@{\extracolsep{\fill}}lrlrr@{}}
\toprule
Problem & $n$ & Selected (by) & No reference & At $t^\star$\\
\midrule
Synthetic, strong & 8{,}192 & 4 bits (test) & 1.48 & 1.52\\
Synthetic, strong & 16{,}384 & 4 bits (test) & 2.15 & 2.26\\
Synthetic, moderate & 8{,}192 & 8 bits (test) & 1.28 & 1.29\\
HIGGS stored, 2M rows & 8{,}192 & 8 bits (test) & 1.28 & 1.14\\
Synthetic, moderate & 16{,}384 & 16 bits (pilot) & 0.04 & 1.41\\
 &  & 8 bits (short pilot) & 0.95 & \\
 &  & 8 bits (FP32 pilot) & 0.75 & \\
 &  & 8 bits (FP32 pilot, Ritz) & 0.65 & \\
HIGGS stored, 8M rows & 8{,}192 & 16 bits (pilot does not factor) & 0.96 & 1.27\\
 &  & 16 bits (FP32 pilot) & 0.90 & \\
 &  & 8 bits (FP32 pilot, Ritz) & 1.08 & \\
Synthetic, weak & 8{,}192 & 16 bits (pilot does not factor) & 0.87 & --\\
 &  & 16 bits (FP32 pilot) & 0.73 & \\
 &  & 16 bits (FP32 pilot, Ritz) & 0.60 & \\
\bottomrule
\end{tabular*}
\end{table}

\paragraph{Results}
Where the spectrum-free form finds an eligible format, the solver selects the same format and pass count as with the reference and takes 1.08--1.15$\times$ the reference-stopped time (Tab.~\ref{tab:noref}).
It finds one in the problems with enough rows per feature for their format and regularization (Fig.~\ref{fig:rowsneeded}), and in no other.
Where a pilot must supply the spectrum, its cost or its accuracy decides the outcome.
With 16,384 features the first pilot takes 13.5~s and puts 8 bits just above the threshold, so the solver falls back to 16 bits, whereas the short pilot selects 8 bits and nearly matches 16 bits.
On HIGGS at 8 million rows and at weak regularization the first pilot's matrix has no Cholesky factor, whereas the FP32 pilot's has one on the same rows.
The FP32 pilot's cost leaves the solver slower than 16 bits in all three problems.
Only the third pilot keeps a speedup, on HIGGS at 8 million rows, where it selects 8 bits and SRGE is $1.08\times$ faster than 16 bits, against $1.27\times$ at the reference pass count.
With 16,384 features the speedup of $1.41\times$ at the reference count still rests on reference inputs.

\subsection{Effects of Rounding Mode and Diagonal Treatment}
\label{sec:ingredients}

\begin{table}[tbp]
\centering
\caption{On B300 at 2 million stored HIGGS rows, 4-bit SR takes 5 passes and corrected RN 12. On H200 the FP64 diagonal saves up to three passes. Time to the target, ms (passes); direct fit: $s$ (target $\le 0.01$) and ms. FP64 diag.: FP64 diagonal; fail: Cholesky failed; nm: not met; \textendash: not run; 4-bit RN: software cast.}
\label{tab:ingredients}
\footnotesize
\setlength{\tabcolsep}{1.6pt}
\begin{tabular*}{\tabw}{@{\extracolsep{\fill}}lrrrrrr@{}}
\toprule
& & & & & \multicolumn{2}{c}{Direct fit}\\
\cmidrule(l){6-7}
Problem & SRGE & RN corr. & RN uncorr. & FP64 diag. & $s$ & ms\\
\midrule
\multicolumn{7}{l}{\emph{B300, 8 bits}}\\
Synthetic, strong, 8,192 & 113.6 (2) & 109.0 (2) & 103.0 (2) & \textendash & 0.066 & 86.3\\
Synthetic, moderate, 8,192 & 112.1 (2) & 112.3 (2) & 121.7 (3) & 114.2 (2) & 1.14 & 86.1\\
Synthetic, moderate, 16,384 & 394.5 (3) & 366.3 (2) & 380.0 (3) & \textendash & 1.16 & 323.3\\
HIGGS stored, 2M rows & 106.4 (2) & 116.4 (3) & 112.8 (3) & \textendash & 0.19 & 80.7\\
HIGGS stored, 8M rows & 413.4 (2) & 484.9 (4) & 471.1 (4) & \textendash & 0.22 & 324.7\\
\midrule
\multicolumn{7}{l}{\emph{B300, 4 bits}}\\
Synthetic, strong, 8,192 & 75.5 (2) & 86.0 (2) & 87.6 (3) & \textendash & 1.20 & 51.2\\
HIGGS stored, 2M rows & 113.3 (5) & 203.9 (12) & 170.0 (10) & \textendash & 5.03 & 52.2\\
HIGGS stored, 8M rows & 371.6 (4) & fail & 757.2 (13) & \textendash & 4.80 & 194.7\\
\midrule
\multicolumn{7}{l}{\emph{H200, 8 bits}}\\
Synthetic, strong, 8,192 & 265.5 (2) & 248.7 (2) & 243.3 (2) & 270.2 (2) & 0.084 & 227.2\\
Synthetic, moderate, 8,192 & 326.8 (5) & 285.0 (4) & 254.3 (2) & 288.7 (2) & 55.29 & 234.4\\
Synthetic, weak, 8,192 & fail & fail & 355.1 (7) & nm & \textendash & \textendash\\
Synthetic, moderate, 16,384 & 1{,}061 (5) & 1{,}004 (4) & 916.0 (2) & 983.8 (3) & 31.51 & 879.0\\
HIGGS stored, 2M rows & 287.5 (3) & 280.4 (4) & 276.6 (3) & 278.5 (2) & 0.35 & 231.1\\
HIGGS generated, 2M rows & 652.2 (3) & 745.5 (4) & 732.6 (4) & 538.8 (2) & 0.34 & 304.4\\
HIGGS generated, 8M rows & 3{,}012 (4) & 3{,}876 (6) & 2{,}956 (4) & 2{,}564 (3) & 1.40 & 1{,}202\\
\bottomrule
\end{tabular*}
\end{table}

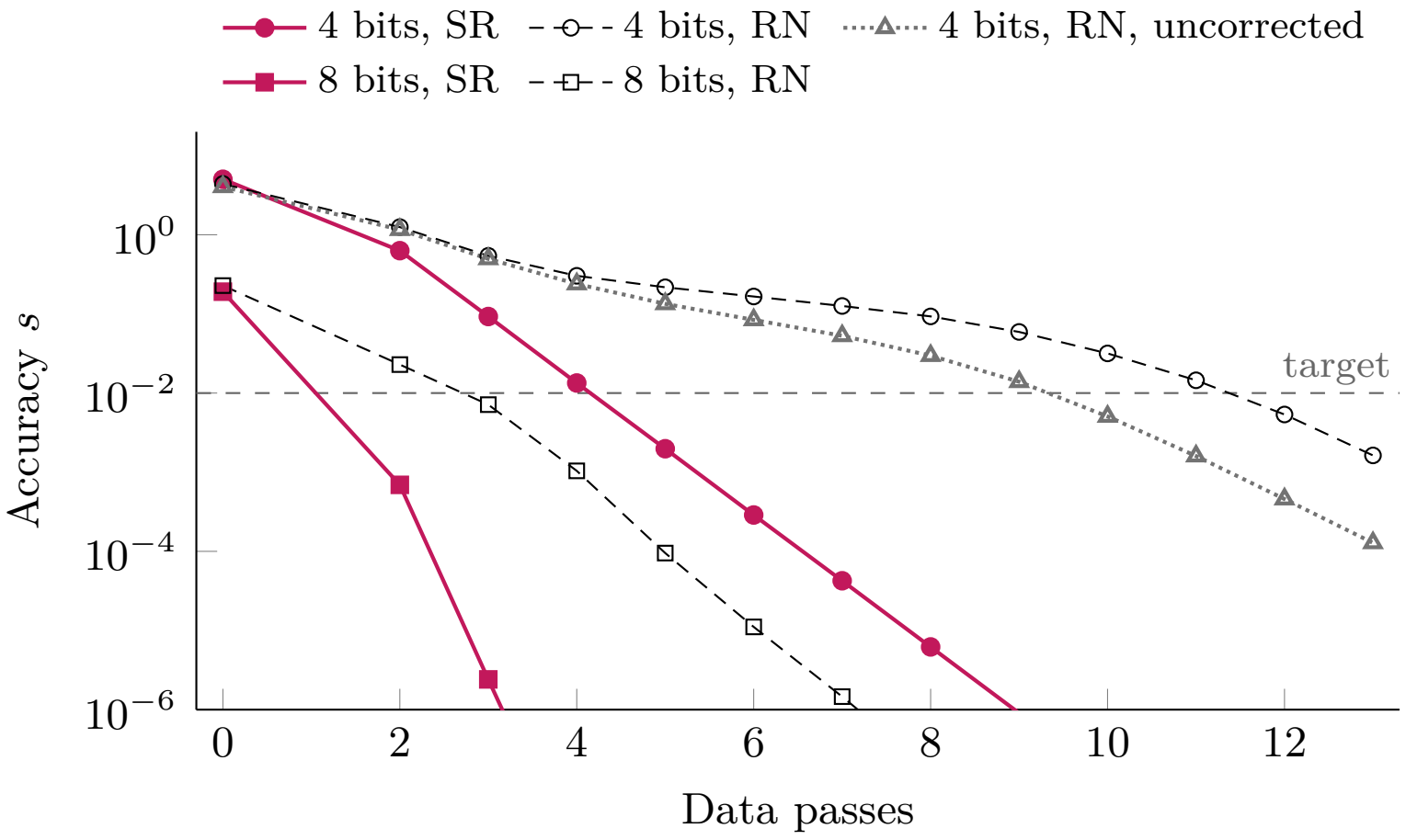
\begin{figure}[tbp]
\Description{Line plot on a logarithmic vertical axis of the accuracy s against data passes from 0 to 13 for five solver variants, with a dashed horizontal target line at 0.01. The 4-bit SR line falls straight and crosses the target at pass 5, the two 4-bit RN lines flatten and cross at passes 10 and 12, and the two 8-bit lines cross at passes 2 and 3.}
\centering
\begin{tikzpicture}
\begin{axis}[
  width=\figw, height=2.26in,
  ymode=log, xmin=-0.3, xmax=13.3, ymin=1e-06, ymax=20,
  xtick={0,2,4,6,8,10,12}, ytick={1e-6,1e-4,1e-2,1},
  axis x line*=bottom, axis y line*=left,
  xlabel={Data passes}, ylabel={Accuracy $s$},
  tick label style={font=\footnotesize}, label style={font=\footnotesize},
  legend style={font=\scriptsize, draw=none, fill=none, at={(0.5,1.02)}, anchor=south, legend columns=3, /tikz/every even column/.append style={column sep=4pt}},
  legend cell align={left}, clip=true,
]
\addplot[black!60, dashed, forget plot] coordinates {(-0.3,0.01) (13.3,0.01)};
\addplot[darkpink, thick, mark=*, mark size=1.6pt] coordinates {(0,5.03) (2,0.63) (3,0.0927) (4,0.0134) (5,0.00198) (6,0.000288) (7,4.25e-05) (8,6.2e-06) (9,9.05e-07)};
\addlegendentry{4 bits, SR}
\addplot[black, densely dashed, mark=o, mark size=1.6pt, mark options={solid}] coordinates {(0,4.39) (2,1.25) (3,0.542) (4,0.303) (5,0.217) (6,0.166) (7,0.126) (8,0.093) (9,0.0592) (10,0.0317) (11,0.0145) (12,0.00536) (13,0.00163)};
\addlegendentry{4 bits, RN}
\addplot[black!55, densely dotted, thick, mark=triangle, mark size=1.8pt, mark options={solid}] coordinates {(0,4.04) (2,1.16) (3,0.496) (4,0.239) (5,0.134) (6,0.0841) (7,0.0529) (8,0.0297) (9,0.0139) (10,0.00507) (11,0.0016) (12,0.000458) (13,0.000128)};
\addlegendentry{4 bits, RN, uncorrected}
\addplot[darkpink, thick, mark=square*, mark size=1.5pt] coordinates {(0,0.191) (2,0.000692) (3,2.41e-06) (4,9.11e-09)};
\addlegendentry{8 bits, SR}
\addplot[black, densely dashed, mark=square, mark size=1.5pt, mark options={solid}] coordinates {(0,0.228) (2,0.0229) (3,0.00714) (4,0.00104) (5,9.51e-05) (6,1.11e-05) (7,1.46e-06) (8,1.73e-07)};
\addlegendentry{8 bits, RN}
\node[anchor=south east, font=\scriptsize, text=black!60, inner sep=1.5pt] at (axis cs:13.3,0.01) {target};
\end{axis}
\end{tikzpicture}
\caption{Under 4-bit SR the accuracy $s$ falls by a steady factor per LSQR iteration and meets the target at pass 5, whereas 4-bit RN needs 12 passes with the diagonal correction and 10 without.
LSQR iterates on HIGGS at 2 million stored rows on B300, seed 1.
At 8 bits both rounding modes meet the target within three passes.}
\label{fig:passes}
\end{figure}

Tab.~\ref{tab:ingredients} compares SR with RN under the same diagonal correction.
Its two RN columns isolate the effect of subtracting the squared rounding errors under RN.
Where corrected RN suffices it is at most 13\% faster than SR, and where it does not, SR saves passes.
The FP64 diagonal saves up to three passes on H200.
The pass counts of SRGE and of its FP64-diagonal variant do not vary across the three seeds, whereas corrected and uncorrected RN are run with one seed.
On HIGGS features, SR needs fewer passes than corrected RN on both devices.
At 4 bits and 2 million rows corrected RN needs 12 passes against 5 and takes 1.8 times as long, and at 8 million rows its Gram matrix is not positive definite.
Fig.~\ref{fig:passes} traces these solves on B300.
At 4 bits the accuracy $s$ falls by a factor of seven to eight per LSQR iteration under SR, whereas under corrected RN the reduction shrinks to as little as 1.3 per iteration before the solve reaches the target.
On the synthetic problem, corrected RN needs the same passes or one fewer.
With its cheaper cast it reaches the target up to 7\% faster at 8 bits on B300 and up to 13\% on H200, both at moderate regularization.
On H200 corrected RN is also faster on stored HIGGS features, where our stochastic cast is software.
SR is therefore the safer default when the rounding bias of the data is not known, since RN can leave an error that more rows do not remove.

\paragraph{Diagonal Correction}
Uncorrected RN leaves the squared rounding errors on the diagonal.
At 4 bits on stored HIGGS features it needs fewer passes than corrected RN at 2 million rows (10 against 12, Fig.~\ref{fig:passes}) and still factors at 8 million, where corrected RN does not.
The squared errors that it keeps are positive and act as added regularization, whereas the correction removes them but not the bias of RN off the diagonal.
On these problems the correction therefore brings no gain under RN.
On B300 it never needs fewer passes than SRGE and needs more at moderate regularization with 8,192 features and on stored HIGGS.
On H200 it instead needs fewer at moderate regularization, meets the target at weak regularization where every corrected 8-bit variant misses it, and needs one more only on generated HIGGS features at 2 million rows.
A cancellation between its uncorrected diagonal and H200's low product would explain the difference between the devices, but we did not measure it.

\paragraph{Direct Fit}
Our direct fit misses the target in every problem with at least 8,192 features (accuracy $s = 0.066$--55), so the low-precision Gram matrix is a preconditioner rather than a solver.
The direct fit carries errors from both the Gram matrix and the rounded right-hand side.
LSQR then refines that fit on the original data.

\section{Discussion and Limitations}
\label{sec:discussion}

\paragraph{Relation to the Theoretical Bound}
The criterion rests on the predicted rounding error rather than on the bound of Eq.~\ref{eq:thm1}.
The bound lies well above the measured error in Fig.~\ref{fig:rows}, which makes it too strict a test for selecting a format.
The analysis therefore explains the rate and the persistent errors, whereas eligibility rests on the measured agreement of Sec.~\ref{sec:criterion-results}.

\paragraph{Implications for Hardware}
Three properties of a device decide whether the method is faster than 16 bits.
The first is a conversion instruction with SR, which B300 has and H200 lacks.
The second is a low-precision product much faster than the 16-bit one, $3.85\times$ at 4 bits on B300 against $1.61\times$ at 8 bits on H200.
The third is a faithful accumulation of the diagonal.
H200's 8-bit product underestimates the diagonal by a fixed fraction at every length and in both library versions, for a cause that we do not know.

\paragraph{Limitations of the Experiments}
Each device is one unit run at or near its power limit, and H200's stochastic cast is untuned software.
The times therefore hold for these units and limits, and we did not measure whether the power limit favors a method.
A single solve at our sizes takes from 16~ms to 3~s, so the time saved is small unless such solves recur, as in tuning, or the problem has more features, where the product costs more passes (Fig.~\ref{fig:stages}).
Every run uses one GPU; the sum over chunks would distribute over several GPUs with one $n\times n$ reduction.
The GPU runs use two row counts, and on HIGGS the regularization parameter changes with the row count, so the dependence on the row count rests on the exact-accumulation study of Fig.~\ref{fig:rows}.
HIGGS is the only application data set on which a low-precision format is eligible; on the turbulence problem no format is eligible, and none meets the target.
Outside the seven B300 problems of Sec.~\ref{sec:noref}, the spectral inputs of the criterion, its accumulation estimate, and the pass count of every timed run come from the FP64 reference.
The stopping test is not evaluated on H200 or with sketch-and-precondition.
Our accumulation measurements do not separate hardware from library kernels.
It remains open how an accumulation error off the diagonal should enter the criterion.

\section{Conclusion}
\label{sec:conclusion}

SRGE uses a low-precision Gram matrix to precondition LSQR on the original data.
After diagonal correction, the rounding contribution to the Gram error bound decreases as \(m^{-1/2}\) for bounded entries and rounding steps, a fixed feature count, and a fixed positive regularization parameter.
Increasing the feature count makes Gram formation a larger share of the solve.
At a fixed row count, regularization parameter, and rounding variance, it also raises the spectrum-free estimate of the Gram error.

With spectral information from an FP64 reference, every tested configuration admitted by the format-selection rule reached the accuracy target within three LSQR passes.
With at least 8,192 stored features, SRGE was up to \(2.3\times\) faster than the fastest tested 16-bit baseline, \(4.1\times\) faster than TF32, and \(41\times\) faster than FP32.
On four B300 problems, the same rule selected a low-precision format using the spectrum-free error estimate. With reference-free stopping, SRGE achieved a \(1.28\)–\(2.15\times\) speedup over the fastest tested 16-bit baseline on those four problems.
Sketch-and-precondition was competitive on B300 and faster on H200. Low-precision Gram formation is most useful when enough rows per feature permit a coarse format and the faster product saves more time than the extra LSQR passes cost.

\bibliographystyle{plainnat}
\bibliography{references}

\end{document}